\documentclass[aps,physrev,twocolumn,superscriptaddress]{revtex4-2}

\usepackage{graphicx}
\usepackage{dcolumn}
\usepackage{bm}

\usepackage{amsmath}
\usepackage{amssymb}
\usepackage{wasysym}
\renewcommand{\selectlanguage}[1]{} 

\usepackage{ragged2e}
\usepackage[format=plain,
            justification=justified,
            labelfont={bf},
            ]{caption}
\DeclareCaptionJustification{justified}{\justifying{}}
\usepackage{subcaption}

\usepackage{float}

\usepackage[T1]{fontenc}

\usepackage[dvipsnames]{xcolor}
\usepackage{hyperref}

\hypersetup{
    colorlinks=true,
    linkcolor=BlueViolet,
    filecolor=BlueViolet,      
    urlcolor=BlueViolet,
    citecolor=BlueViolet,
    }
    
\usepackage{siunitx}
\usepackage{wrapfig} 

\usepackage{microtype}
\begin{document}

\title{Hybrid Holographic Acoustic Tweezers 
}

\author{Barnaby Emmens}
\email[]{Contact author: barnaby.emmens@bristol.ac.uk}
\affiliation{
School of Physics, Faculty of Science and Engineering, University of Bristol, Bristol, United Kingdom
}

 \author{Valeria Sandoval Torres}
 \author{James P. K. Armstrong}%
 \affiliation{Department of Clinical Sciences, Bristol Medical School, Faculty of Health and Life Sciences, University of Bristol, Bristol, United Kingdom}

\author{Adrian Barnes}
\affiliation{
School of Physics, Faculty of Science and Engineering, University of Bristol, Bristol, United Kingdom
}
\author{Bruce Drinkwater}
\affiliation{
School of Electrical, Electronic and Mechanical Engineering, Faculty of Science and Engineering, University of Bristol, Bristol, United Kingdom
}

\date{\today}

\begin{abstract}
Phased arrays of ultrasonic transducers can generate reconfigurable acoustic holograms that are used to perform dynamic, contactless manipulation with a variety of samples. However, manufacturing constraints often limit the spatial resolution of these arrays. We introduce a hybrid holographic method that reduces the element pitch required to generate dynamic, high-fidelity holograms. We split the desired holograms into dynamic and static parts, delegating the dynamic components to the phased array, and the static component to a higher-resolution 3D-printed resin hologram, which is placed on top of the phased array. We use this method to construct a device, called a Hybrid Holographic Acoustic Tweezer (HyHAT), that can selectively trap and move a fixed ovarian cancer spheroid around a Petri dish. We use hydrophone scans to compare the pressure fields generated by the HyHAT and a non-hybrid source, showing that the HyHAT produces a more uniform field and requires only one-quarter of the driving voltage to achieve the same peak RMS pressure. In simulations, we show that a focused vortex trap generated by the HyHAT is up to three times stiffer than one generated by a phased array with the same geometry and source amplitude. Experimentally, this reduces the mean trapping time from \qty{23}{s} to \qty{3}{s}. Finally, we discuss the importance of matching the symmetry of the active elements to the source phase-map, and the effect that spatial resolution has on the range of numerical apertures the device can operate at. The HyHAT is designed to be economical and straightforward to construct and modify, which we hope will encourage the development of a more accessible platform for experimentation with acoustic tweezers.
\end{abstract}

\maketitle

\section{Introduction}

The acoustic radiation force is used to perform contactless manipulation of samples both underwater and in air, and can selectively manipulate specific samples, or pattern many samples simultaneously. 
The motivation behind this work is to design an \textit{active} underwater acoustic tweezer (named in analogy to the optical tweezer \cite{ashkinOpticalTrappingManipulation1997}) that is simple enough to be used by a wide variety of scientists, not just those with advanced ultrasonics expertise and manufacturing facilities.
This is inspired by the effectiveness of TinyLev (a widely used in-air levitation device  \cite{marzoTinyLevMultiemitterSingleaxis2017}), which has found many applications due to its simple, open source design.
Our test case is to selectively trap and move a spheroid - a spherical aggregate of cells that is used in 3D biological modelling \cite{mossEngineering3DStructure2025} - in a Petri dish.

The typical method for selectively trapping samples like spheroids is to use a focused acoustic vortex  \cite{bareschObservationSingleBeamGradient2016,baudoinFoldingFocalizedAcoustical2019,guoReviewAcousticVortices2022} which can be generated most easily by placing a \textit{passive} 3D-printed resin hologram on a single ultrasonic transducer   \cite{meldeHologramsAcoustics2016,liInPetridishAcousticVortex2025}. However, although this method is relatively straightforward, and can produce high-fidelity fields, the acoustic traps are \textit{static}. 

When a \textit{dynamic} acoustic trap is needed, phased arrays of ultrasonic transducers are typically used. By electronically modifying the phase of each transducer a variety of acoustic traps can be generated, moved or modified without any physical changes to the apparatus. However, ultrasonic phased arrays were initially developed for the sensing industry and remain expensive. To perform acoustic manipulation research, phased arrays for imaging have been repurposed   \cite{coxAcousticHologramEnhanced2019}, or custom devices have been built using traditional methods   \cite{yang3DAcousticManipulation2022,yangSelfNavigated3DAcoustic2021,courtneyIndependentTrappingManipulation2014}. 
Manufacturing phased arrays with small element pitches, and array controllers with a high number of channels is challenging. Consequently, to maintain an aperture size necessary for achieving sufficiently powerful focused beams, the spatial phase resolution of the source is often sacrificed.

Despite these challenges phased arrays have been shown to manipulate samples dynamically: Courtney et al.  \cite{courtneyIndependentTrappingManipulation2014, courtneyDexterousManipulationMicroparticles2013} used an inwards firing ring of 64, \qty{2.35}{MHz} elements, and researchers working at the Shenzhen Institutes of Advanced Technology have produced a number of publications using single-sided phased arrays, at \qty{1}{MHz} \cite{hu3DAcousticTweezers2021,yangSelfNavigated3DAcoustic2021} and \qty{3}{MHz} \cite{yang3DAcousticManipulation2022} (256 and  64 element arrays respectively), to manipulate samples both \textit{in vitro}  \cite{gaoMultifunctionalAcousticTweezer2023} and \textit{in vivo}  \cite{yangInvivoProgrammableAcoustic2023}. 

Although these proof-of-concept devices exist they have not become widespread, in part because they still require advanced manufacturing facilities. To address this problem we introduce Hybrid Holographic Acoustic Tweezers (HyHATs) that combine the benefits of \textit{active} phased arrays, and higher-resolution, but \textit{passive}, 3D printed resin holograms. HyHATs maintain a low element density, but we show that they are still capable of effectively manipulating biological samples in standard laboratory containers such as Petri dishes. 

The most closely related work to this was presented by Cox \textit{et al.} who explored the relationship between element density and the quality of the field, and demonstrated the use of a phased array to steer a holographically focused beam in 1D \cite{coxAcousticHologramEnhanced2019}. Here we extend their results by investigating how adding a \textit{passive} hologram affects the acoustic radiation forces on a sample, generalise the principle to design both the \textit{passive} and \textit{active} holograms, and show how the combination of the two can make a simple and effective acoustic tweezer.

Although we demonstrate hybrid holography by performing particle manipulation, it is fundamentally a general method to reduce the number of elements in a phased array whilst preserving the active area and phase resolution of the device. Therefore, it may benefit work in both ultrasound imaging and therapeutic ultrasound, where methods for active beam-forming are of great importance.

First we shall introduce and describe theoretically how to generate a hybrid hologram, then discuss the performance benefits, and finally show experimentally the ability of the HyHAT system to efficiently manipulate spheroid samples.

\section{Theory}

\begin{figure}
    \centering
    \includegraphics[width=\linewidth]{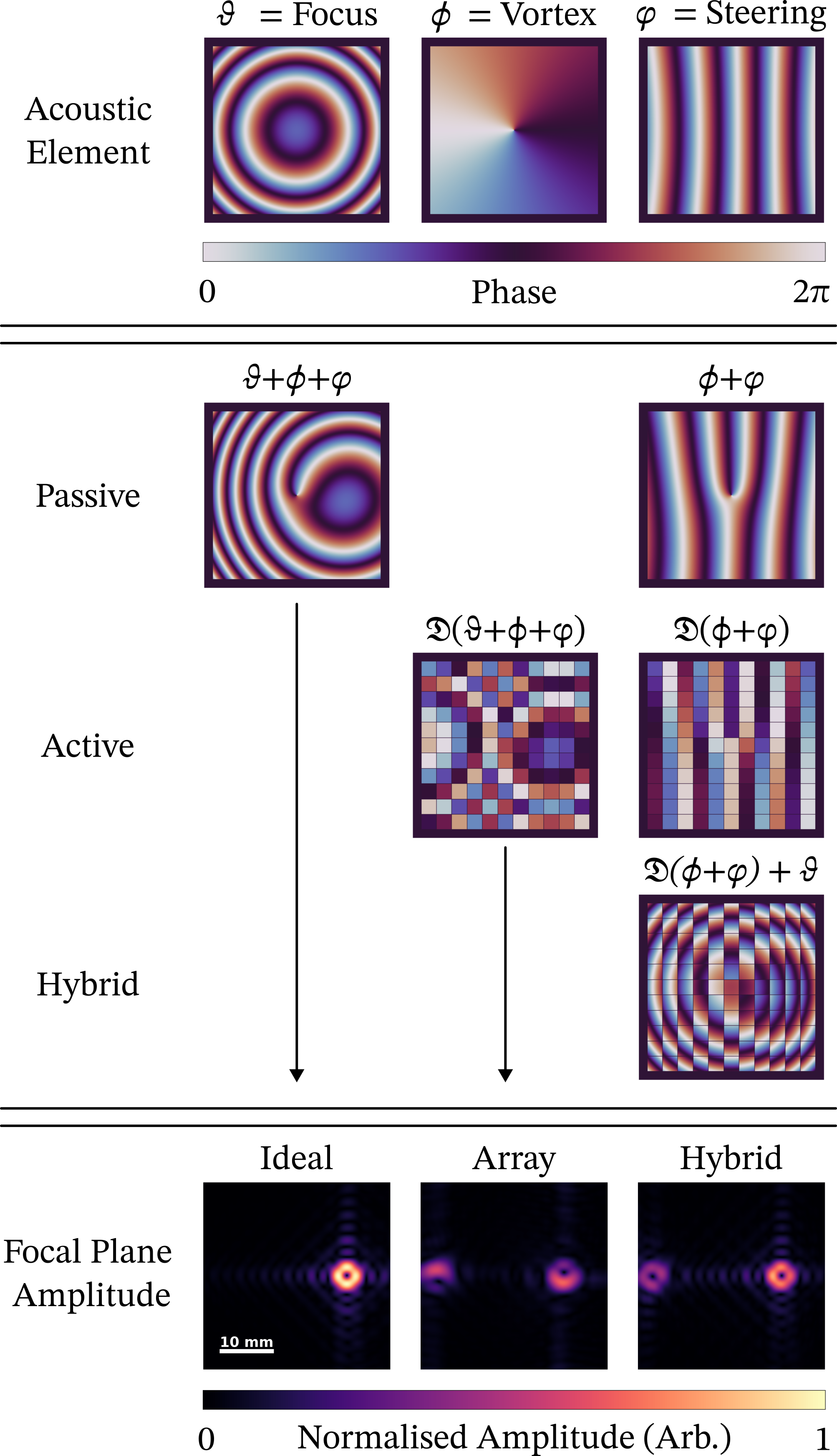}
    \caption{Schematic showing the different combinations of source phases to create ``Ideal'',  ``Array'' and ``Hybrid'' acoustic sources. The Array has a centre frequency of \qty{1}{MHz}, a focal depth $z_0=$\qty{50}{mm}, and \qtyproduct{11 x 11}{} square elements with a pitch of \qty{3.1}{mm} ($\sim$ \qty{2}{\text{$\lambda$}}) to match the device described in §~\ref{sec:Hardware}. We use the angular spectrum method  \cite{63AngularSpectrum2022} to propagate the source pressure field to the focal plane and normalise the pressure amplitude to the peak of the Ideal result.}
    \label{fig:AcousticElements}
\end{figure}

The key concept that a HyHAT uses is to delegate the \textit{dynamic} component $\alpha(t)$ of a source phase map to an \textit{active} source, and the \textit{static} component $\beta$ to a \textit{passive} source (which typically has a higher spatial resolution). 
Here we use $t$ to indicate that a phase component can be changed over time -- later we shall replace $t$ with explicit \textit{active} variables.
Separating the \textit{dynamic} and \textit{static} components leads to an increase in the effective spatial phase resolution of the source while allowing it to remain \textit{dynamic}. 
Here, the ideal source phase $\Phi_{\mathrm{Ideal}}$ is linearly separable and we use the operator $\mathfrak{D}$ to denote the discretisation of a continuous phase map onto a grid of elements, by taking the circular mean of the phase across each element:

\begin{align}
\Phi_{\mathrm{Ideal}} &= \alpha(t) + \beta \\
\Phi_{\mathrm{Array}} &= \mathfrak{D}\left[\alpha(t) + \beta\right]\\
\Phi_{\mathrm{Hybrid}} &= \mathfrak{D}\left[\alpha(t)\right] + \beta
\end{align}
By discretising some of the ideal phase map, in the case of $\Phi_{\mathrm{Hybrid}}$, or all of it, in the case of $\Phi_{\mathrm{Array}}$, we introduce phase errors which will distort the desired field. To quantify these effects we find the absolute error ($AE$) of the source phases:
\begin{align}
    \label{eq:AE}
    AE(t) &= \left|\mathfrak{W}_{[-\pi,\pi)}\left[\Phi_{\mathrm{Ideal}}-\Phi_{X}(t)\right]\right|
\end{align}
where $\mathfrak{W}_{[-\pi,\pi)}$ is an operator that wraps the phase: $-\pi \leq \Phi < \pi$, and $\Phi_{X}(t)$ is either $\Phi_{\mathrm{Array}}$ or $\Phi_{\mathrm{Hybrid}}$. We will also calculate the mean absolute error over the whole array ($MAE$) to compare different array/hybrid geometries.

\begin{figure}
    \centering
    \includegraphics[width=1\linewidth]{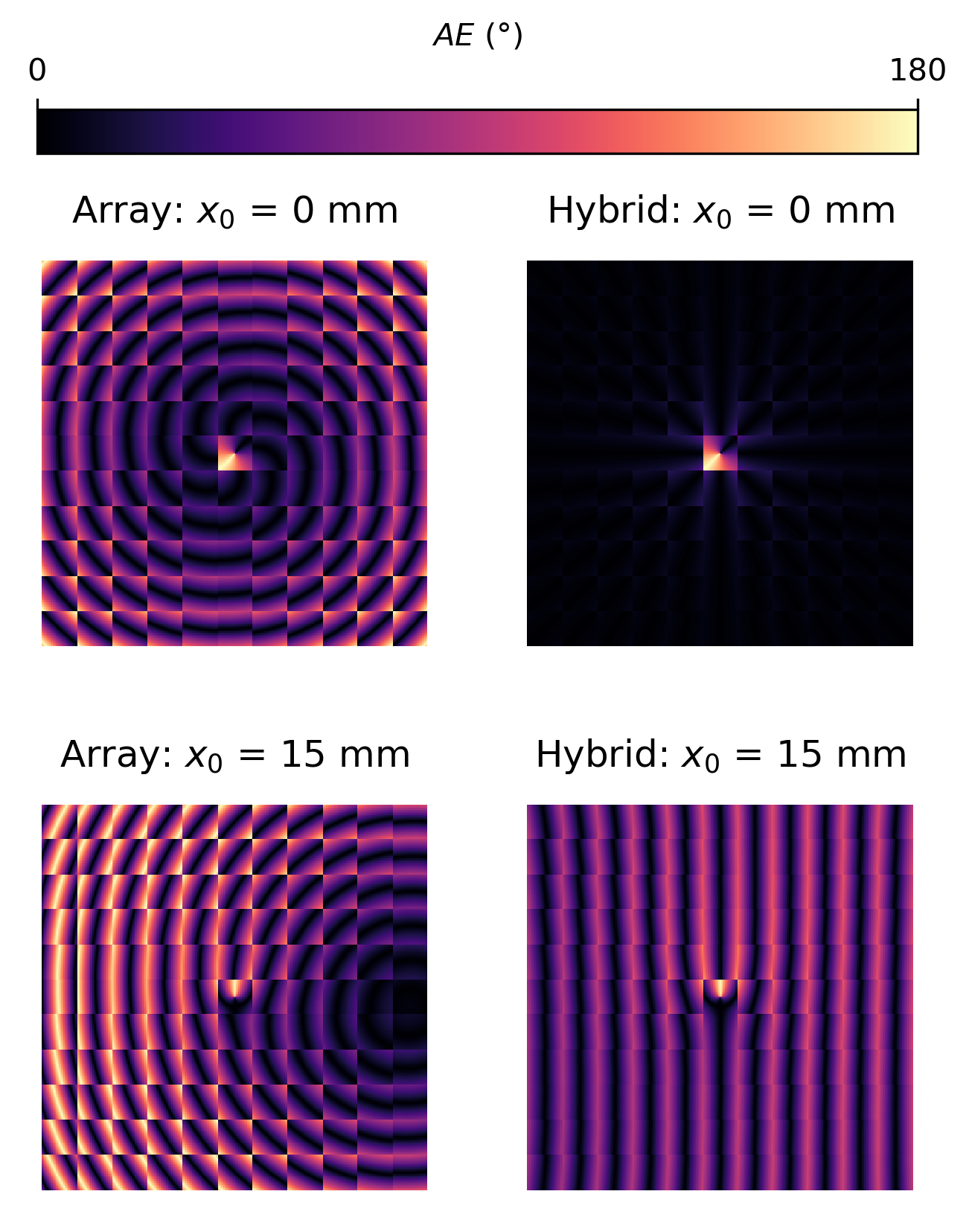}
    \caption{Maps of the $AE$ for the Array and Hybrid sources at $x_0 =$ \qty{0}{mm} and \qty{15}{mm}. For the Array source the error map shifts with the focal point, but for the Hybrid source the $AE$ increases more uniformly across the source.}
    \label{fig:AE}
\end{figure}

This description is general, so for the rest of the paper we demonstrate its usefulness in the specific case of the focused vortex. Using a focused vortex allows us to decompose the source phase map into \textit{acoustic elements}  \cite{marzoHolographicAcousticElements2015} which can be easily distributed between the 3D-printed hologram and the array. In our experiment we manipulate samples in a Petri dish at a fixed distance $z_0$ from the acoustic source (an 11$\times$11 array of square elements). This means the lens performs most of the focusing, and the steering and vortex components are performed by the phased array. Figure~\ref{fig:AcousticElements} shows graphically how the different acoustic elements are combined. This can be written as:
\begin{align}
    \Phi_{\mathrm{Ideal}} &= \phi(\ell) + \theta(x_0,y_0)\\
    \phi(\ell) &= \operatorname{atan2}\left( y,x \right)\ell\\
    \theta(x_0,y_0) &= k\sqrt{(x-x_{0})^2+(y-y_{0})^2+z_{0}^2}
\end{align}
where $\ell$ is the topological charge of the vortex \cite{dennisWaveVortices502025}, $(x,y)$ is the position in the source plane, with the origin at the centre of the array, $\mathbf{r_0} = (x_0,y_0,z_0)$ is the position of the focus, and $k=2\pi/\lambda$ for a wavelength $\lambda$. 
We emphasise $x_0$, $y_0$ and $\ell$ because these are the \textit{active} variables we wish to control.
It would be perfectly reasonable to assign the vortex element $\phi(\ell)$ to the \textit{static} part, further improving the fidelity of the field, however this would prevent one from generating a  ``balanced'' vortex which alternates between left- and right-handed  ($\ell=\pm1$) chirality; a technique used to mitigate the torque applied to the particle by each single-handed vortex  \cite{marzoAcousticVirtualVortices2018}.
The array component simply becomes:
\begin{equation}
\Phi_{\mathrm{Array}}=\mathfrak{D}\left[\phi(\ell) + \theta(x_0, y_0)\right]
\end{equation}
but for the hybrid result must we separate $\theta(x_0, y_0)$ into separate focusing $\vartheta$ and steering $\varphi(x_0, y_0)$ parts:
\begin{align}
    \Phi_{\mathrm{Hybrid}} &= \mathfrak{D}\left[\phi(\ell) + \varphi(x_0, y_0)\right] + \vartheta\\
    \varphi(x_0, y_0) &= \theta(x_0, y_0) - \vartheta\\
    \vartheta &= k\sqrt{x^2+y^2+z_{0}^2}
\end{align}

In this example:
\begin{align}
    \alpha(t) &= \phi(\ell) + \varphi(x_0, y_0)\\
    \beta &= \vartheta
\end{align}
so that if the discretisation is omitted $\alpha(t) + \beta=\phi(\ell) + \theta(x_0,y_0)$, and we recover $\Phi_{\mathrm{Ideal}}$. Crucially, the steering part $\varphi(x_0, y_0)$ also accounts for the change in focal distance required to keep the focal point in the same plane. 
This is in contrast to the steering method often used (for example in \cite{coxAcousticHologramEnhanced2019}), where the beam is steered along an arc of constant radius which can take it out of the target plane.

From the static phase map $\beta$ we can calculate the thickness $h$ of the lens at a given point with:
\begin{equation}
\label{eq:thickness}
    h = h_0 + \frac{ \mathfrak{W}_{[0,2\pi)} \!\left[\beta(x,y)-\beta_0\right] }{ k_h-k_m }
\end{equation}
where $k_h$ and $k_m$ are the wavenumbers in the holographic lens and the medium; in this case resin and water.  To reduce the thickness of the lens, and therefore attenuation of sound, we wrap the phase map to make an acoustic Fresnel-style lens. We also subtract a constant phase $\beta_0 = \operatorname{min}(\beta)$ which places the zero phase at the centre of the lens. This maximises the radius of the central smooth area, outside of which the phase wrapping makes the surface of the lens discontinuous.
We add $h_0$ to prevent the lens from having anywhere with zero thickness. We found that any insertion losses introduced by the lens are outweighed by the increase in focusing efficiency it provides. 

We assume that the sound propagates normally through the lens and the plane wave locally gains a different phase at each point in the source plane  \cite{meldeHologramsAcoustics2016}, however, in practice the lens is not flat and internal reflections will modify the output. Zhang \textit{et al.} \cite{zhangEndtoendDesignMultifunctional2026} and  Stanziola \textit{et al.}  \cite{stanziolaPhysicsBasedAcousticHolograms2023} discuss methods for optimising the  geometry of a lens to accurately produce the target phase map should this simplified calculation of $h$ be insufficient.

Because the steering part $\varphi(x_0, y_0)$ is discretised, increasing the steering distance changes the phase errors and thus the quality of the field.
Figure~\ref{fig:AE} shows how the structure of the $AE$ is different for the array and hybrid sources as the beam is steered (here we steer the beam in the focal plane by changing $x_0$ and setting $y_0=0, z_0 = $\qty{50}{mm}).

\begin{figure}
    \centering
    \includegraphics[width=1\linewidth]{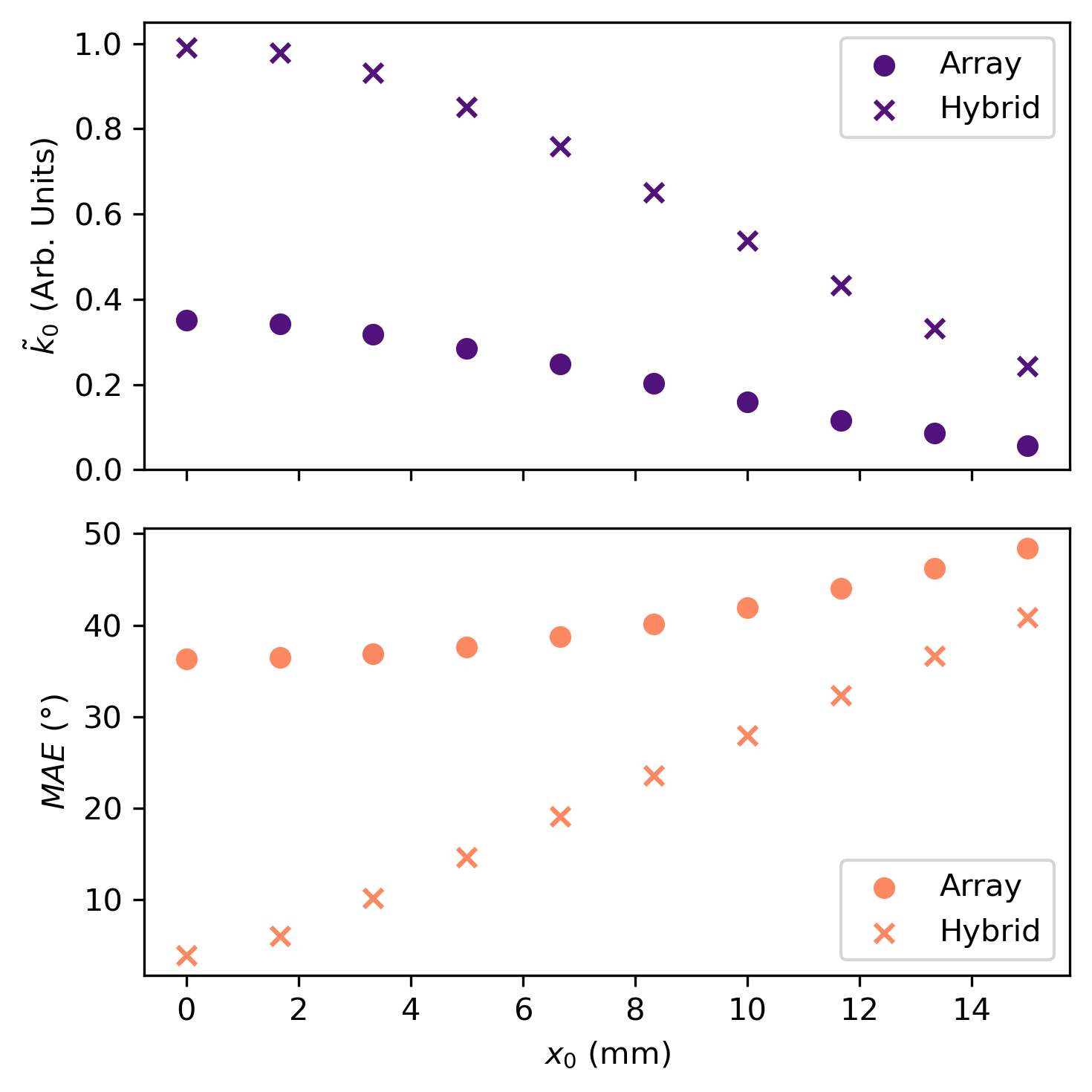}
    \caption{$MAE$ increases, and stiffness $\tilde{k}_{0}$ decreases, at different rates for the Array and Hybrid sources as the beam is steered off-axis. Although $MAE$ and $\tilde{k}_{0}$ appear to be strictly negatively correlated this is not the case (See Appendix~\ref{SI:MAEvsStiff}). $\tilde{k}_{0}$ is normalised to $k_0(x_0=0,y_0=0)$ for an ideal vortex.}
    \label{fig:PeakStiffnessHybridvsArrray}
\end{figure}

Figure~\ref{fig:PeakStiffnessHybridvsArrray} shows the impact that this has on the $MAE$ and trapping stiffness $k_{0}$ generated in the target plane. We define $k_{0}$ as the Frobenius norm \cite{golubMatrixComputations1996} of the Hessian of the Gor'kov-potential at the centre of the vortex ($\mathbf{r_0}$): 
\begin{equation}\label{eq:Stiff}
k_{0}(\mathbf{r_0}) = \left\lVert\mathbf{H}_{U(\mathbf{r_0})}\right\lVert_F
\end{equation}
We use the Frobenius norm because it captures the stiffness in all directions, accounting for any asymmetries in the force field. Note that we apply this metric only to vortices $\ell=\pm 1$. For higher order vortices, or acoustic traps in general, it may not provide a useful comparison as the effective part of the trap may not be so centralised.
To calculate the Gor'kov potential \cite{bruusAcoustofluidics7Acoustic2012} we use a particle with the following properties: speed of sound $c_p = $  \qty{2340}{\meter / s}, radius $a=\lambda/10$, and density $\rho_p = $\qty{1.05}{g/cc}. We state the density and speed of sound as they are more readily provided by microsphere manufacturers. These are used to calculate the isentropic compressibility term in the Gor'kov potential: $\kappa= 1/\rho c^2$.

At low steering angles the hybrid result is close to ideal, but as the steering angle increases the $MAE$ of $\Phi_{\mathrm{Hybrid}}$ increases faster than the $MAE$ of $\Phi_{\mathrm{Array}}$ and their performance converges. However, in a standard \qty{35}{mm} diameter Petri dish it is unnecessary to steer the beam further than \qty{15}{mm}, and in this regime the benefits of the hybrid method are clear - in the best case (on-axis) the 3D printed hologram increases the stiffness approximately threefold.

\raggedbottom

\begin{figure}[h]
    \centering
    \includegraphics[width=\linewidth]{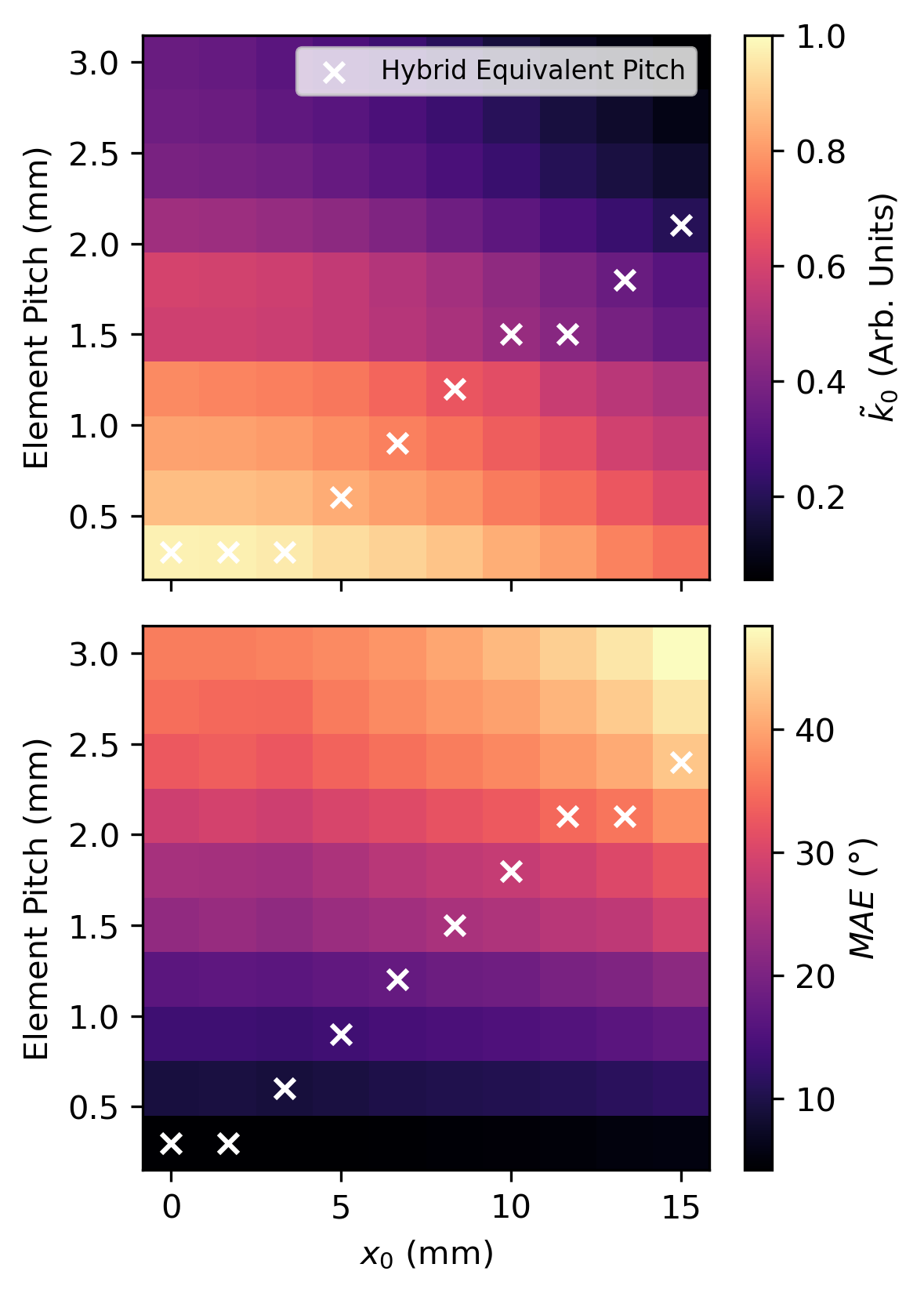}
    \caption{For an array (non-hybrid) source we calculate the $MAE$ and normalised trap stiffness $\tilde{k}_{0}$ over different steering distances $x_0$ and element pitches. For each $x_0$ we calculate the $MAE$ and $\tilde{k}_{0}$  generated by the hybrid source and find the element pitch that has the nearest stiffness. The Hybrid source we use here has an \textit{active} element pitch of \qty{3.1}{mm} to match the worst-case array result.}
    \label{fig:HybridPitchEquivalent}
\end{figure}

An alternative to the hybrid method is to increase the density of the elements in a standard array. Figure~\ref{fig:HybridPitchEquivalent} compares the performance of the hybrid array to arrays with the same area, but different element pitches and steering distances. 
To emphasise the improvement provided by the hybrid source we find the ``Equivalent Pitch'', which is the element pitch a standard array (\textit{i.e.} with no holographic lens) would need to achieve the same trapping stiffness as the hybrid source. We calculate this over the range of steering distances shown in the previous figures (\ref{fig:AE} and \ref{fig:PeakStiffnessHybridvsArrray}).
In every case the hybrid method has a smaller equivalent pitch than the array, and for steering distances less than \qty{5}{mm} it is within 15\% of the ideal stiffness.

\begin{figure*}
    \centering
    \includegraphics[width=1\linewidth]{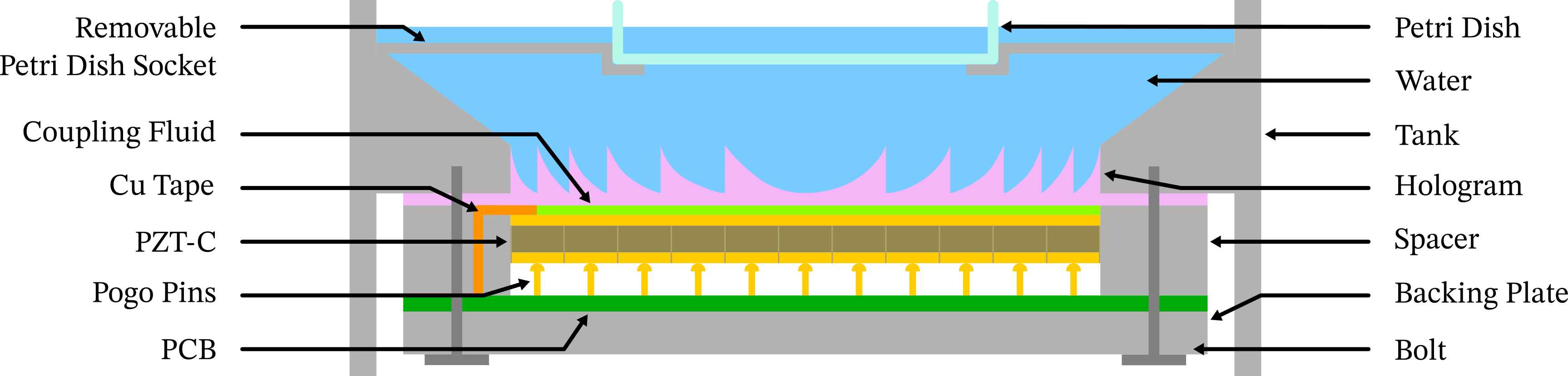}
    \caption{Cross-section of hybrid transducer array. See Appendix~\ref{app:Photos} for photographs.}
    \label{fig:DeviceCrossSection}
\end{figure*}

\newpage
\flushbottom

\section{Hardware}\label{sec:Hardware}

In this section we discuss the design of the hybrid transducer array.  To ensure the device is accessible to a wide audience of researchers, all components are either off-the-shelf parts, made-to-order at low-cost, or easy to make with basic laboratory workshop facilities. 
The device prioritises the ability to be disassembled and modified, and at the time of writing cost approximately £500 to construct -- significantly less than commercial alternatives which can cost tens of thousands of pounds. 

A bill of materials, CAD files and relevant python scripts, to be used as an example for the manufacture and operation of this device, can be found here: \cite{BemmensHyHATResources,BemmensVerasonicsAcousticTweezer}.

Figure~\ref{fig:DeviceCrossSection} shows a cross-section of the hybrid transducer array. It holds a Petri dish at its surface and is acoustically coupled to the transducer through a water chamber. The acoustic hologram forms, and is glued to, the bottom of the chamber, keeping the electronics dry. A made-to-order \qty{1}{MHz} 1-3 piezo-composite (``PZT-C'') plate is used as the phased array. It has a common ground on the top and an \qtyproduct{11 x 11}{} grid of square elements cut into the electrode on the bottom with a \qty{3.1}{mm} pitch and \qty{0.1}{mm} kerf (\textit{Smart Material GmbH, Germany}). 

The PCB connects a matching \qtyproduct{11 x 11}{} grid of Pogo-pins to a set of four standard \qty{50}{mil} IDC connectors which allow the device to be connected in turn to the array controller. Pogo-pins are used instead of conductive epoxy or soldering to reduce any requirements for skilled assembly by hand.
To connect the common ground electrode on the PZT-C to the PCB we place a small tab of copper tape between the PZT-C and the hologram.
The PCB is custom made, but not too complex to design as it is fundamentally a physical connector -- the work is simply a matter of connecting the Pogo-pins to the IDC pins. Such PCBs can be made at low cost by a number of companies.

The whole device is clamped together with four M3 bolts (evenly torqued -- we used \qty{34}{N cm} for the sake of consistency) and a stiff backing plate -- we used a block of aluminium. This construction allows the most valuable PCB and PZT-C components to be re-used if the device needs to be modified for different experiments. 

The hologram is 3D printed with a Formlabs Form 3 printer using Clear Resin V4. 
Because the hologram is being compressed by the Pogo-pins it needs to be stiff enough to resist deformation, so we also add a uniform $h_0 =$~\qty{3.14}{mm} (5/\qty{4}{\text{$\lambda$}}) layer to the thickness of the lens. 

Instead of gluing the lens to the PZT-C we use a thin layer of vacuum pump oil to prevent any air gaps. Water-based coupling gels were not used because they slowly evaporate. Contrary to traditional phased array designs no efforts are made to reduce ringing in the transducer; the ringing is used to increase the power output of the system. To this end we omitted the typical backing layers found in commercial arrays that might introduce mechanical damping. 

Compared to commercial phased arrays, the main difference to emphasise is that the electrical and acoustic connections are easily reversible. We do not glue the lens on and we do not solder the wires. This allows the device to be adapted easily, reducing the risks associated with experimenting with valuable components.

\subsection{Array Controllers}

Every transducer array needs a system of driving electronics and here we used the commercially available 128 channel Verasonics Vantage System (VSX). However, this HyHAT device is not exclusively compatible with Verasonics, it uses standardised \qty{50}{mil} IDC connectors to help preserve compatibility with a variety of driving electronics. 

VSX was designed for imaging and is in widespread use. It is available with various Extended Transmit and HIFU options, but we demonstrate that it can transmit enough power for sample manipulation in its standard configuration when combined with a suitable transducer. If the holographic lens is replaced with a flat sheet of acrylic to create a ``standard'' array, the system is barely able to trap and move samples. However, with the increase in fidelity provided by the addition of the hologram the complete system was powerful enough to cause jetting at the water surface and move samples reliably.

Unlike the continuous waveforms typically used to perform acoustic manipulation with single channel devices, the VSX produces discrete pulses. The timing of the pulses can be controlled and we found the values shown in Table~\ref{tab:TW_Params} to be effective. These parameters create a driving signal that is on for the first half of the pulse and off for the second half, but because of the ringing in the system the resulting waveform is somewhat extended, reducing the gaps between pulses.

The VSX is a closed system but there has been some work on more accessible devices; Weber  \cite{weberScaleableMultichannelSquareWave2025} 
has developed a phased array signal generator using Raspberry Pi components, but multichannel amplification circuits are still rare. 
Alternative control methods also exist, for example using light projectors and an array of photo-resistors to control the transducer array  \cite{goyalAllopticallyControlledPhasedarray2025}.

\begin{table}[h]
    \centering
    \begin{tabular}{c|c}
        \textbf{Parameter}& \textbf{Value}\\
        \hline \\[-8pt]
        \hspace{1em} Pulse Repetition Frequency \hspace{1em} & \qty{50}{kHz}\\
        Cycles per Pulse & 10\\ 
        Centre Frequency& 1.06~MHz\\
        Driving Voltage& \hspace{1em} 3.2--20~$\mathrm{V_{pk-pk}}$\hspace{1em} \\
        Element Pitch& \qty{3.1}{mm}\\
        Kerf & \qty{0.1}{mm}\\
        Elements per Side& 11\\
    \end{tabular}
    \caption{Parameters for the transmit waveform and PZT-C geometry. 
    }
    \label{tab:TW_Params}
\end{table}

\vspace{-1.5em}

\section{Hydrophone Measurements}

\begin{figure}
    \centering
    \begin{subfigure}{1\linewidth}
        \centering
        \includegraphics[width=\linewidth]{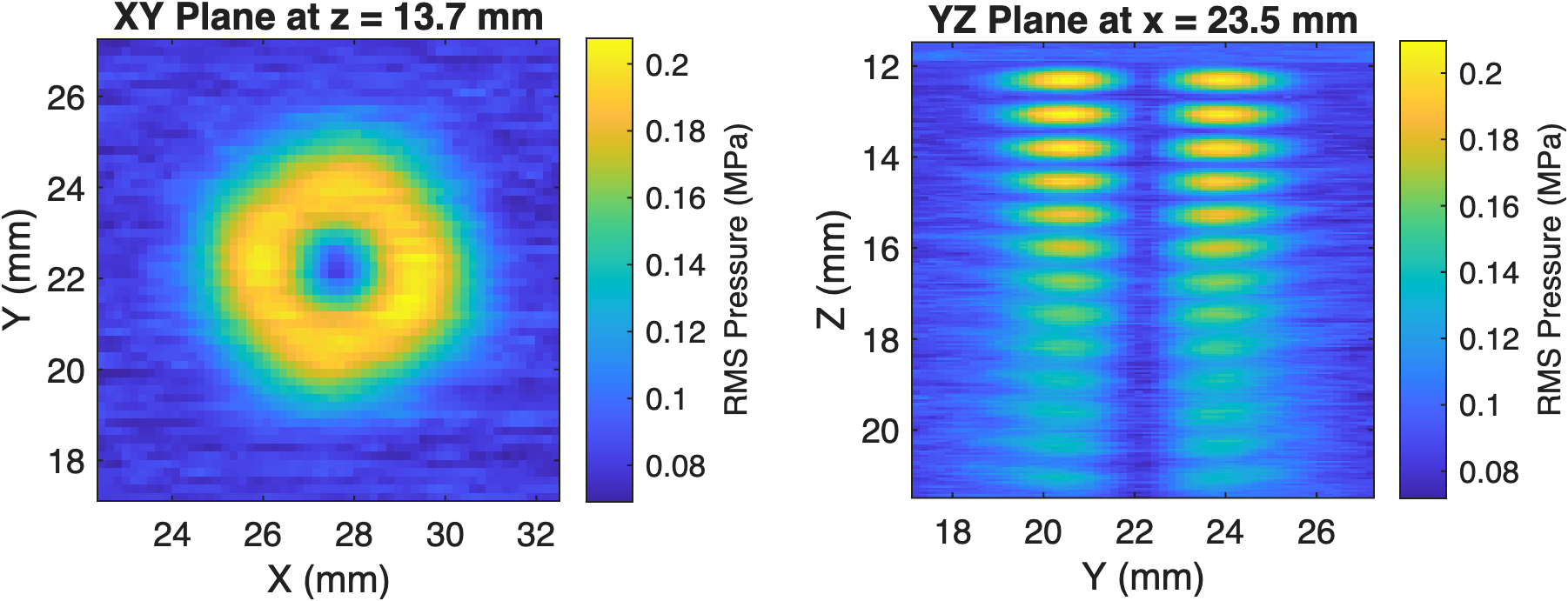}
        \caption{Hybrid source \qty{5}{V_{pk-pk}}.}
        \vspace{1em}
        \label{fig:Mk2_FOH}
    \end{subfigure}
    \vfill
    \begin{subfigure}{\linewidth}
        \centering
        \includegraphics[width=\linewidth]{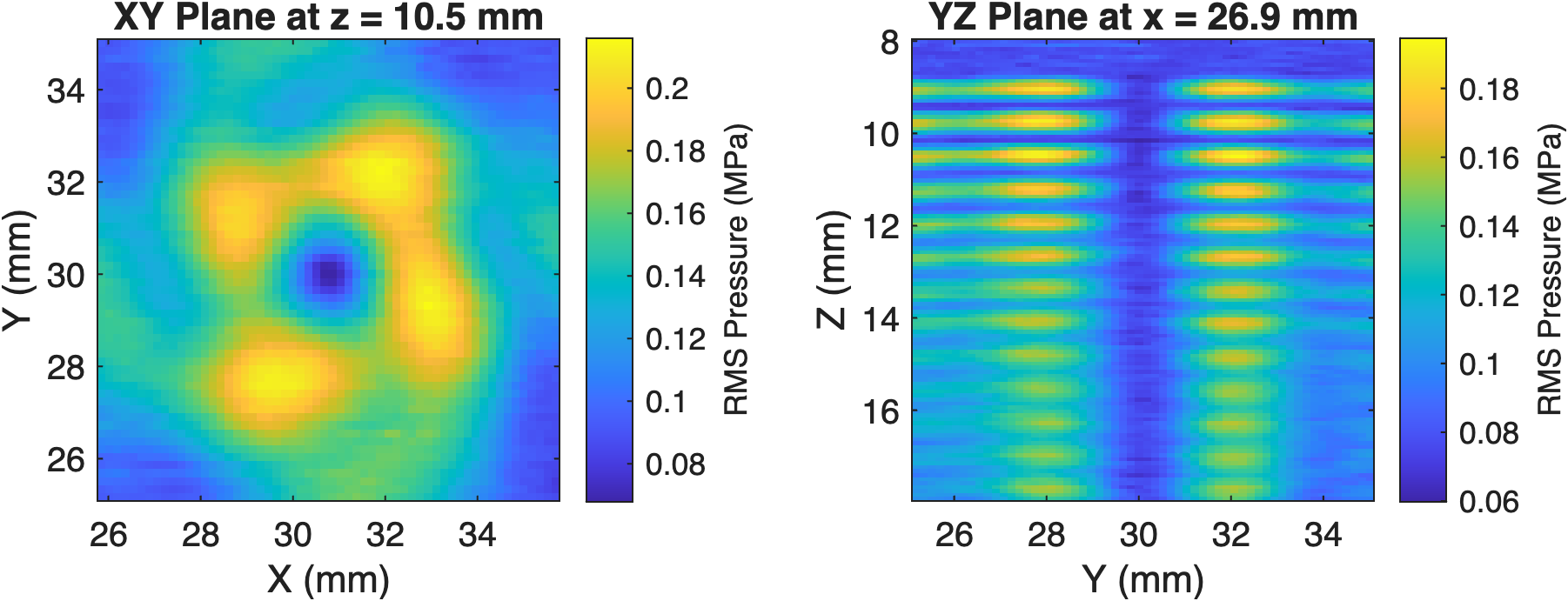}
        \caption{Array source \qty{20}{V_{pk-pk}}.}
        \label{fig:Mk1_20Vpkpk}
    \end{subfigure}
    \caption{Hydrophone scans comparing the acoustic pressure field with (\subref{fig:Mk2_FOH}) and without (\subref{fig:Mk1_20Vpkpk}) an acoustic lens. We use dissimilar voltages to match the peak RMS pressure. 
    The \textit{X, Y} coordinates used here are relative to the origin of the scanning stage and independent from the field.
    }
    \label{fig:FOH_comparison}
\end{figure}

To measure the increase in fidelity introduced by using a lens to focus the beam, we compared the pressure fields with and without a lens. 
The pressure fields were measured with a fibre-optic hydrophone (\textit{Precision Acoustics, U.K.}) mounted on a custom made 3D scanning rig. In the no-lens case we used a \qty{4.5}{mm} layer of acrylic (which is equal to the mean thickness of the resin lens) instead. Figure~\ref{fig:FOH_comparison} shows that the pressure field generated by the Hybrid source is more uniform, and that for the Array source to achieve a similar peak RMS pressure, it needs to be driven at four times the voltage. 
For the hydrophone measurements and the sample manipulation demonstration shown later we use a lens focused at $z_0 = $\qty{50}{mm}. 

\section{Manipulation Demonstration} 

To demonstrate the improvement in trapping strength provided by the HyHAT, we repeatedly trapped a fixed ovarian cancer spheroid with a diameter of $\sim$\qty{500}{\micro \metre}. Then we showed that we can use the phased array to move the spheroid around the Petri-dish

To produce the spheroid, SKOV-3 cells were seeded into 96-well ultra-low attachment plates (8000 cells/well) and cultured in high-glucose Dulbecco's Modified Eagles Medium supplemented with 10\% (v/v) foetal bovine serum, \qty{2}{mM} L-glutamine, and 1\% (v/v) penicillin / streptomycin solution (\qty{0.1}{\micro L} media/well). The cells were incubated at \qty{37}{\degreeCelsius} with 5\% CO$_{2}$ for five days without disturbance, before partially replenishing with fresh media (\qty{50}{\micro L} per well). At day 6, the spheroids were fixed with 4\% formaldehyde solution for 30 min at room temperature, washed with phosphate buffered saline (PBS), and stored at \qty{4}{\degreeCelsius} in PBS containing 0.02\% (w/v) sodium azide to prevent microbial contamination. 

A pipette with a truncated tip was used to place the spheroid into the Petri dish at a random position in or near the vortex. After $\sim$\qty{5}{s} the trap was turned on. We used a FLIR Blackfly S BFS-U3-32S4C with Pimoroni CAM011 lens to capture video of the movement, and extracted the trajectories of the spheroid from the video with the Fiji TrackMate plug-in \cite{schindelinFijiOpensourcePlatform2012}.

\begin{figure}
    \centering
    \includegraphics[width=1\linewidth]{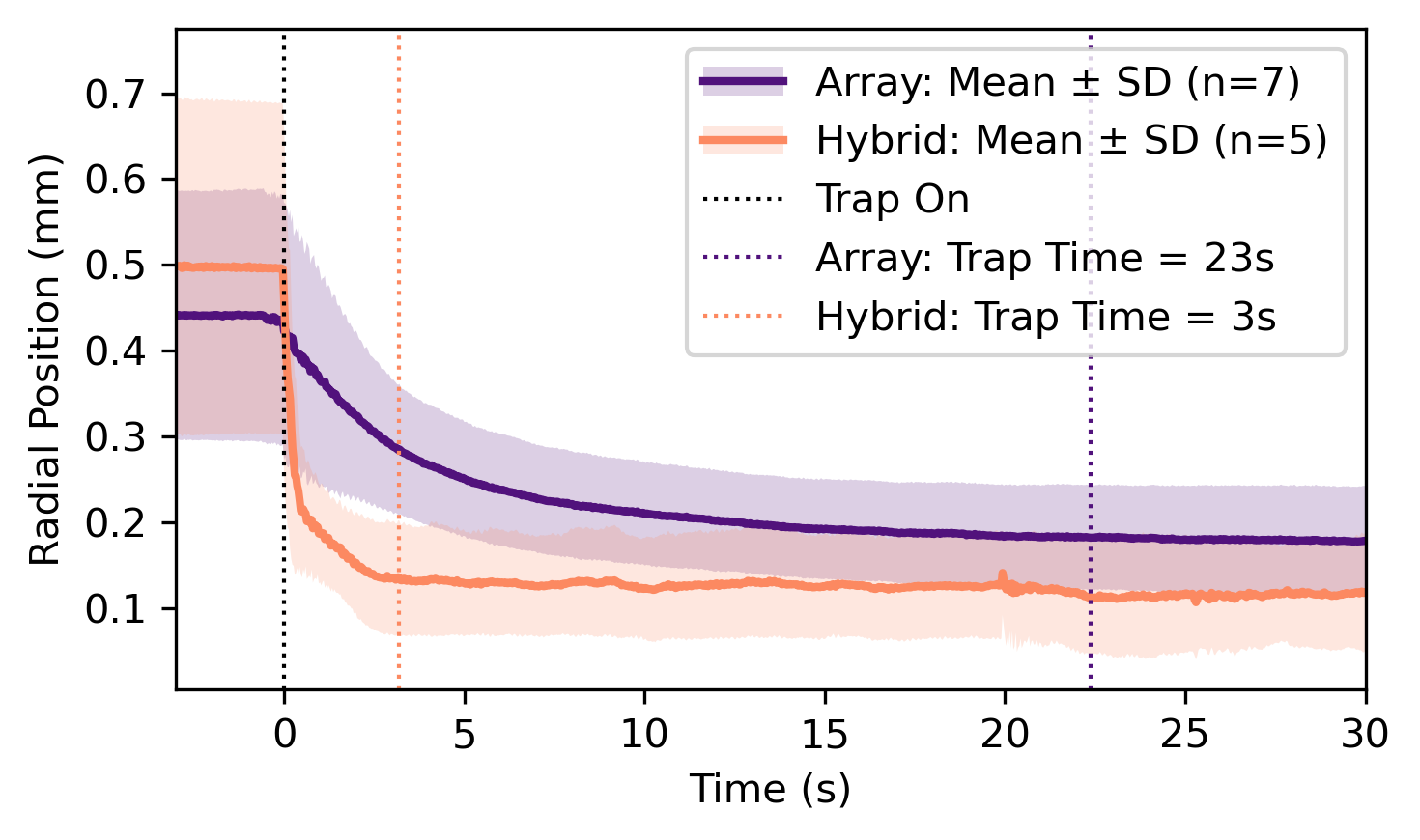}
    \caption{Mean radial trajectory of the trapped spheroids. The ``Trap Time'' is measured between the spheroid moving \qty{0.1}{mm} away from its initial position to within \qty{0.1}{mm} of its final position. $n$ is the number of trajectories included in the mean.}
    \label{fig:RadTraj}
\end{figure}

In  Figure~\ref{fig:RadTraj} we plot the mean radial trajectory of the trapped spheroids; demonstrating that using the Hybrid source reduced the mean trapping time from \qty{23}{s} to \qty{3}{s}. 
For some of the repeats the spheroid was placed outside of the trapping radius of the vortex (which was measured to be \qty{0.84}{mm} -- See Appendix~\ref{SI:RawTrajectories}) and subsequently was not trapped. These results are from Figure~\ref{fig:RadTraj}, but the complete dataset can be found in Appendix~\ref{SI:RawTrajectories}.

\begin{figure}
    \centering
    \begin{subfigure}{0.48\linewidth}
        \centering
        \includegraphics[width=\linewidth]{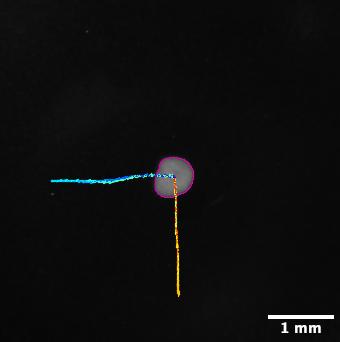}
        \caption{}
        \label{fig:2mmL}
    \end{subfigure}
    \hfill
    \begin{subfigure}{0.48\linewidth}
        \centering
        \includegraphics[width=\linewidth]{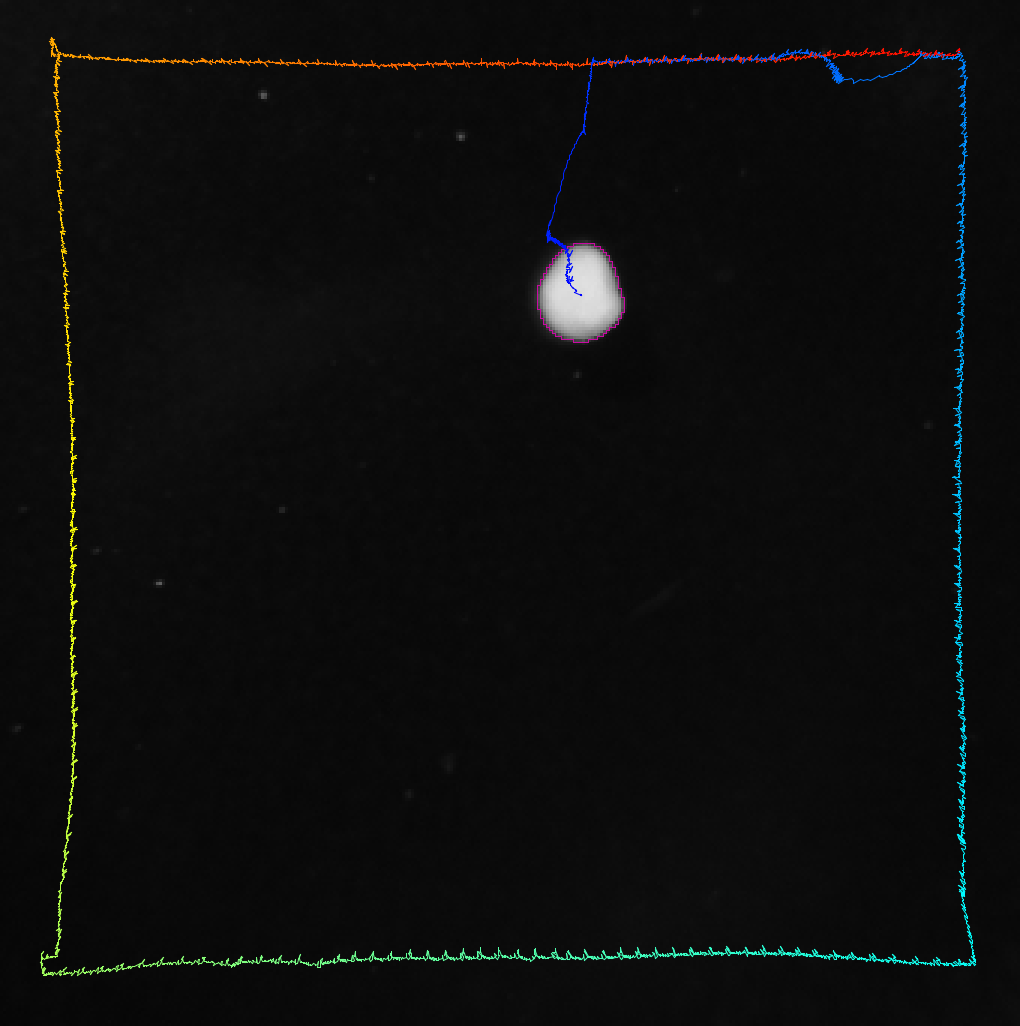}
        \caption{}
        \label{fig:FOVSquare}
    \end{subfigure}
    \vfill
    \begin{subfigure}{0.48\linewidth}
        \centering
        \includegraphics[width=\linewidth]{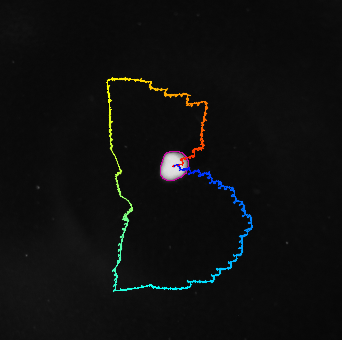}
        \caption{}
        \label{fig:B}
    \end{subfigure}
    \hfill
    \begin{subfigure}{0.48\linewidth}
        \centering
        \includegraphics[width=\linewidth]{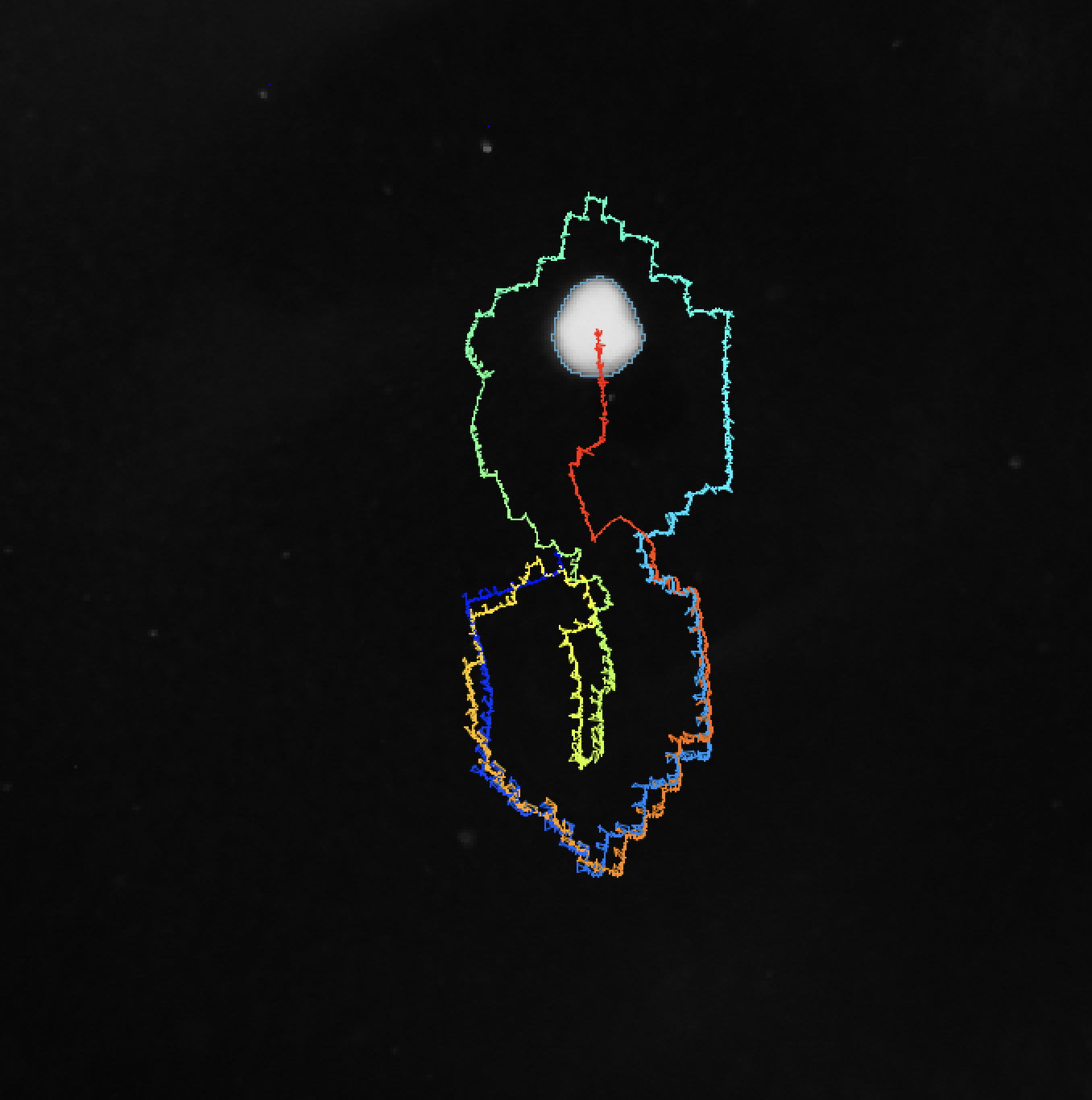}
        \caption{}
        \label{fig:CoolS}
    \end{subfigure}
    \caption{Trajectories of the spheroid when moved by the HyHAT in \qty{0.1}{mm} steps in $x$ or $y$. The paths are not pre-programmed and were drawn out live, taking roughly one step every second -- completing a whole image in a couple of minutes. The colour is used to indicate the passage of time. (\subref{fig:2mmL}) shows two perpendicular lines that extend 2mm in each direction; the spheroid moves in a straight line to the limit and then back again. (\subref{fig:FOVSquare}) shows that the sample can be moved around the entire field of view -- roughly \qty{5}{mm} square. (\subref{fig:B}) and (\subref{fig:CoolS}) show the letter B and the ``Cool S''  \cite{CoolSWikipedia}, respectively. The scale bar in (\subref{fig:2mmL}) applies to all the images.}
    \label{fig:SpheroidPatterns}
\end{figure}

Having shown that the HyHAT improves trapping performance we used the device to actively move the spheroid around the Petri dish. In Figure~\ref{fig:SpheroidPatterns} we trace out some shapes by moving the trap in discrete \qty{0.1}{mm} steps. 
Deviations from the expected path may be caused by friction of the spheroid on the Petri dish, or the asymmetry of the spheroid generating uneven drag forces.

\section{Discussion}

\subsection{Source Symmetries}

\begin{figure*} 
     \centering
    \includegraphics[width=\linewidth]{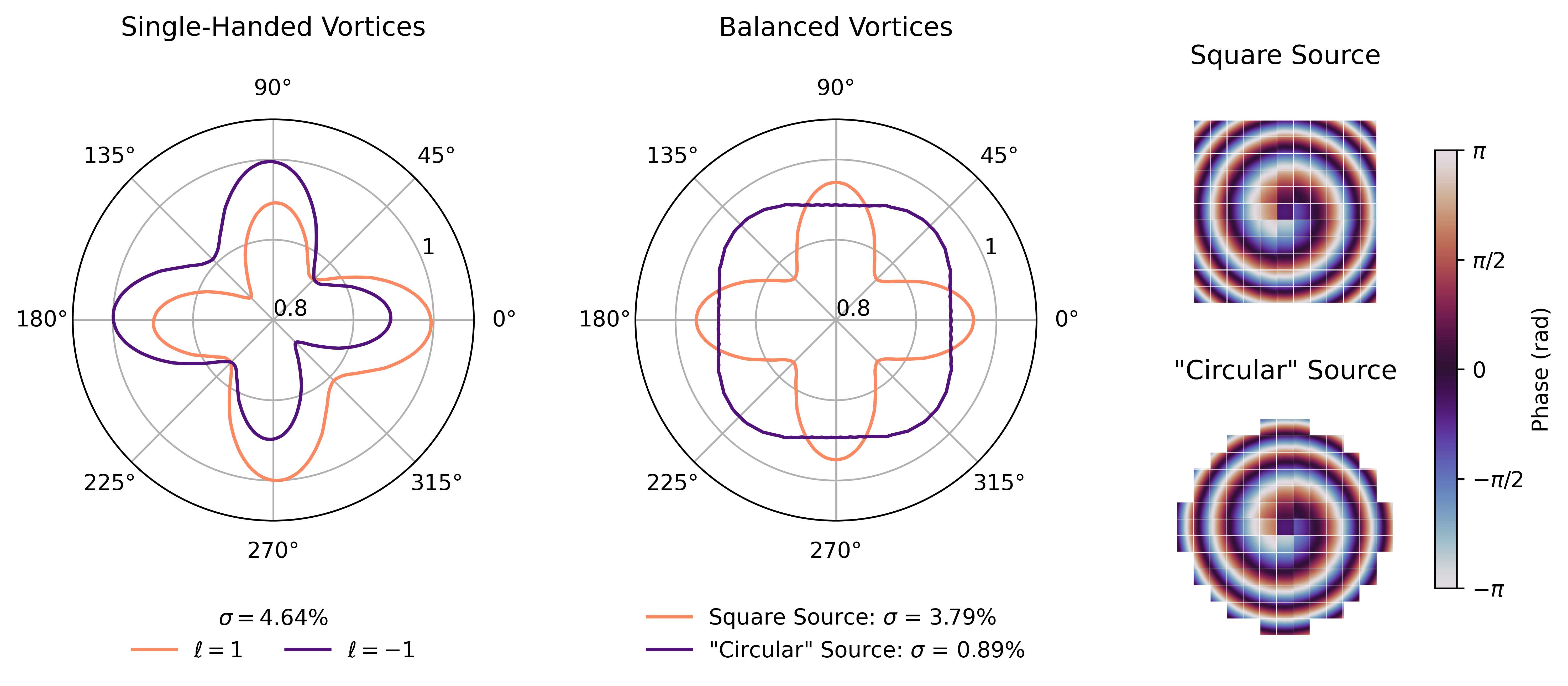}
    \caption{Polar plots of the normalised Gor'kov potential around the anti-nodal radius of a vortex. The left-hand plot shows the asymmetry in the field due to the discretisation of oppositely-handed vortices (using a square source). The central plot shows the time-averaged potential for a balanced vortex, generated by both square and ``circular'' sources. We include the standard deviation from the mean potential $\sigma$ to quantify the deviation from the exactly circular shape expected from an ideal source. The potential is normalised to the maximum generated by a single-handed vortex.} 
    \label{fig:vortex_comparison} 
\end{figure*}

Previously, we claimed that a ``balanced'' vortex is used to control the torque applied to the sample in the trap, but using a balanced trap also has a second benefit. This is because the potential distribution of a single-handed focused vortex, generated by an undersampled source, is asymmetrical. So when the topological charge is mirrored this asymmetry is also mirrored, and by time-averaging the two patterns the resultant potential landscape becomes symmetrical (Figure~\ref{fig:vortex_comparison}). In practise this also means that left- and right-handed vortices have different trapping centres. For a single polyethylene microsphere (\qty{1.050}{g/cc}, $\diameter = $ \SI[separate-uncertainty=true,multi-part-units=single]{390 \pm 35}{\micro \metre} -- \textit{Cospheric, U.S.A.}),
we measured an offset of \SI[separate-uncertainty=true,multi-part-units=single]{150 \pm 50}{\micro \metre}, which may need to be accounted for when accurately positioning samples.

Figure~\ref{fig:vortex_comparison} also shows a result for a ``Circular'' source. 
Thus far we have used a rectangular matrix of elements, which is typical when using a dice-and-fill manufacturing method for the PZT-C. However, this may not be ideal if the acoustic tweezing fields have a strong circular symmetry. 
For example, an ideal focused vortex should have a uniformly high potential in all directions, but in Figure~\ref{fig:vortex_comparison} we can see the rectangular symmetry of the source is reflected in the distribution of potential. To prevent this effect, the symmetry of the source aperture should match the symmetry of the phase map.
This can be done, without changing the active area, number of elements or manufacturing method, simply by using a larger \qtyproduct{13 x 13}{} array and only connecting the 121 most central elements.

\subsection{Surface Distortion}
In the design of the HyHAT (Figure~\ref{fig:DeviceCrossSection}) the transducer is pointing towards an air-water interface, so as the acoustic pressure at the focal point increases the surface of the water is lifted up \cite{sisombatContactlessDeformationFluid2023,sisombatWaterAirInterface2022}. This surface curvature creates a secondary lensing effect which distorts the trap, introducing a ``secondary focal point'', and because the stability of the trap depends on the diameter of the vortex relative to the sample \cite{drinkwaterOptimalAcousticTrapping2026,zhouEffectParticleSize2025}, this can make the trap unstable.
Therefore a balance must be found between a powerful acoustic field and a well-formed trap. 
For particle manipulation we used \qty{10}{V_{pk-pk}} which equates to a peak RMS pressure of around \qty{0.35}{MPa} (out of a maximum of $\sim$\qty{0.70}{MPa} at \qty{20}{V_{pk-pk}}). Appendix~\ref{app:SurfDef} shows hydrophone scans of the pressure field at different voltages. 

\newpage

\subsection{Numerical Aperture}

\begin{figure}[h]
    \centering
    \includegraphics[width=\linewidth]{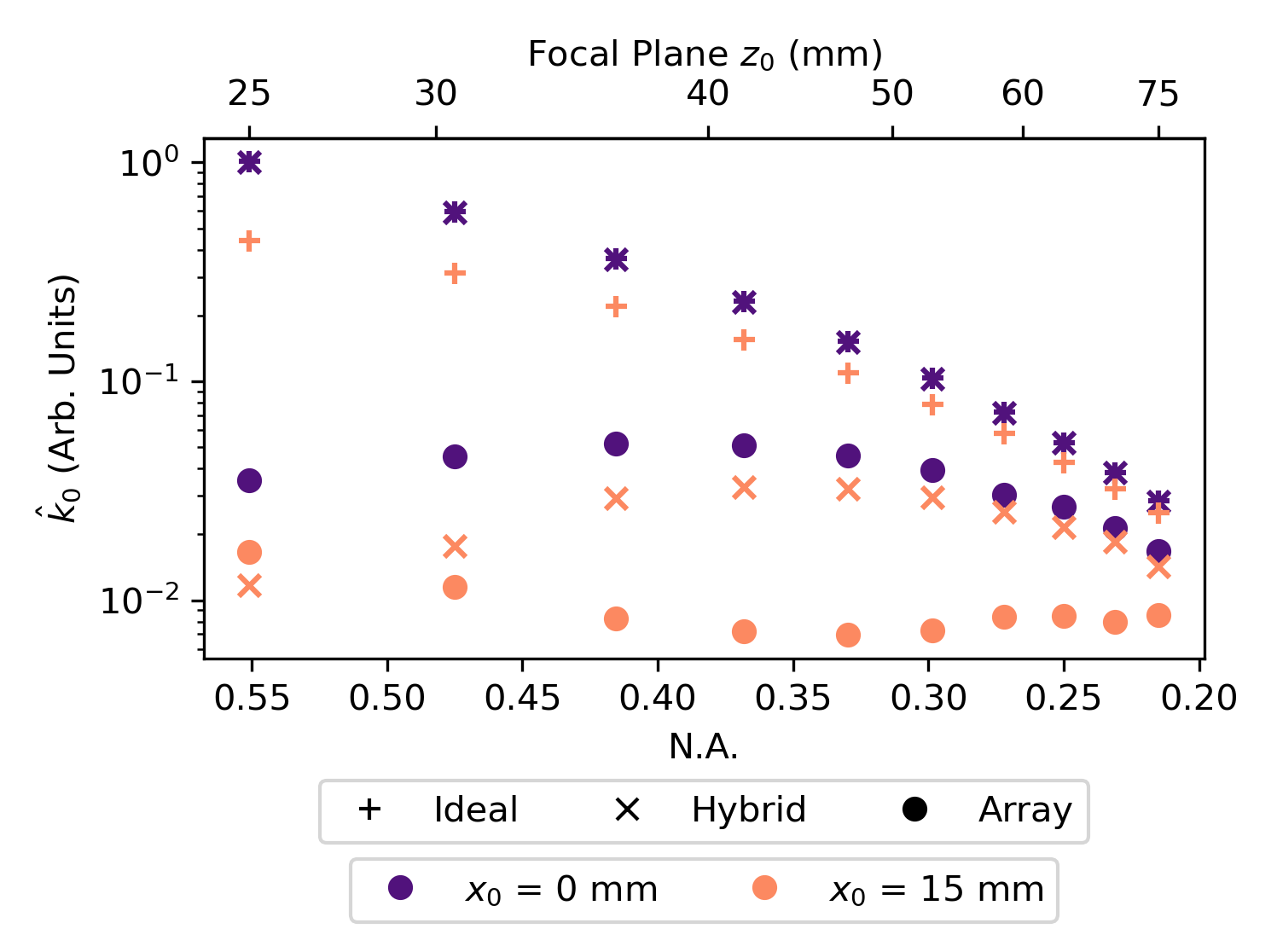}
    \caption{Normalised trapping stiffness $\hat{k}_{0}$ at different numerical apertures N.A. (i.e. $z_0$), for both on-axis and at the maximum steering distance $x_0=$ \qty{15}{mm}. 
    $\hat{k}_{0}$ is calculated as before (Equation~\ref{eq:Stiff}), but is normalised to the highest value in this plot. }
    \label{fig:FocalPlaneOpt}
\end{figure}

Contreras \textit{et al.} suggest that increasing the numerical aperture $N.A.$ increases the lateral trapping forces  \cite{contrerasRoleNumericalAperture2026}. 
For a circular aperture with radius $R$:
\begin{equation}\label{eq:NA}
    N.A. = \sin{\left[\tan^{-1}\left(\frac{R}{z_0}\right)\right]}
\end{equation}
This would suggest that reducing $z_0$ should be beneficial when the aperture is fixed.
However, for an array that has a large element pitch, this may not be the case. The source may be too coarsely-sampled to properly resolve such a close focus. In contrast, the increased resolution available with a \textit{passive} source means that it can accurately focus much closer, generating significantly higher trapping stiffnesses. Figure~\ref{fig:FocalPlaneOpt} plots the normalised stiffness $\hat{k}_0$ against $z_0$ both on-axis, and off-axis. On-axis $\hat{k}_{0}$ increases by 220\% for the Hybrid source if the focal plane is moved from $z_0=$ \qty{50}{mm} to \qty{35}{mm}, but for the Array source $\hat{k}_0$ only increases by 20\%. When $x_0=$ \qty{15}{mm}, the Array cannot form a well-defined focus at any numerical aperture so $\hat{k}_0$ doesn't follow the same trend (but is included for completeness). The Hybrid source performs much better at $x_0=$ \qty{15}{mm}, but has a peak $\hat{k}_0$ around $z_0\approx$ \qty{45}{mm}, indicating that the focal distance we used experimentally (\qty{50}{mm}) was close to optimal for this steering range. Experimentally the steering range we used was only $\sim$\qty{5}{mm}, and in this case a hybrid source should perform better at a higher numerical aperture.

\clearpage

\section{Conclusion}

We introduced the concept of a hybrid hologram that divides the \textit{static} and \textit{dynamic} components of an acoustic hologram between lower-resolution \textit{active} and higher-resolution \textit{passive} sources. 
Using a focused vortex as an example we showed that this can significantly increase the stiffness of an acoustic trap, without requiring a phased array with a high density of elements. 
This makes the hardware easier to construct and we presented a design for a hybrid holographic acoustic tweezer that is capable of selectively moving a fixed ovarian cancer spheroid around a standard Petri dish.
We also show that using ``balanced'' vortices and matching the symmetry of the source to the target field further improves its quality.
The HyHAT was designed to be easy to construct, modify and use, and in tandem with ongoing development of MHz phased array controllers, we intend for this work to become part of a complete system for research in underwater acoustic tweezing, biomedicine, and beyond.

\section*{Data Availability}
The data that support the findings of this article are publicly available on Zenodo \cite{HyHATExpData}.

\section*{AI Use Disclosure}
Generative AI (Copilot for Enterprise) assisted with the writing of code used to run the simulations and data analysis presented in Figures~\ref{fig:AE}, \ref{fig:PeakStiffnessHybridvsArrray}, \ref{fig:HybridPitchEquivalent} and \ref{fig:RadTraj}. 
We (the authors) have reviewed, and where necessary corrected, all generated code and accept full responsibility for its output.
Generative AI has also been used to review and proof-read drafts of this work, but it has not been used to write any part of the manuscript. Generative AI has not been used to conceptualise any scientific ideas, design any experiments or hardware, or decide the scope or content of this work.

\section*{Author Contributions}

\textbf{Barnaby Emmens:} Conceptualisation, Investigation, Methodology, Software, Formal Analysis, Writing – Original Draft, Writing – Review \& Editing; \textbf{Valeria Sandoval Torres:} Resources, Writing – Original Draft; \textbf{James P. K. Armstrong:} Resources, Writing – Review \& Editing; \textbf{Adrian Barnes:} Writing – Review \& Editing, Supervision; \textbf{Bruce Drinkwater:} Funding Acquisition, Writing – Review \& Editing, Supervision.

\begin{acknowledgments}
We would like to thank the University of Bristol staff and technicians for their support.
James Armstrong acknowledges funding from a UKRI Future Leaders Fellowship (MR/V024965/1, UKRI2056).
Barnaby Emmens acknowledges the support of the Engineering and Physical Sciences Research Council Doctoral Training Program.
Bruce Drinkwater acknowledges support of the Engineering and Physical Sciences Research Council (EP/Z534171/1).
\end{acknowledgments}

\appendix
\raggedbottom

\section{Error Stiffness Correlation}\label{SI:MAEvsStiff}

\begin{figure}[H]
    \centering
    \includegraphics[width=\linewidth]{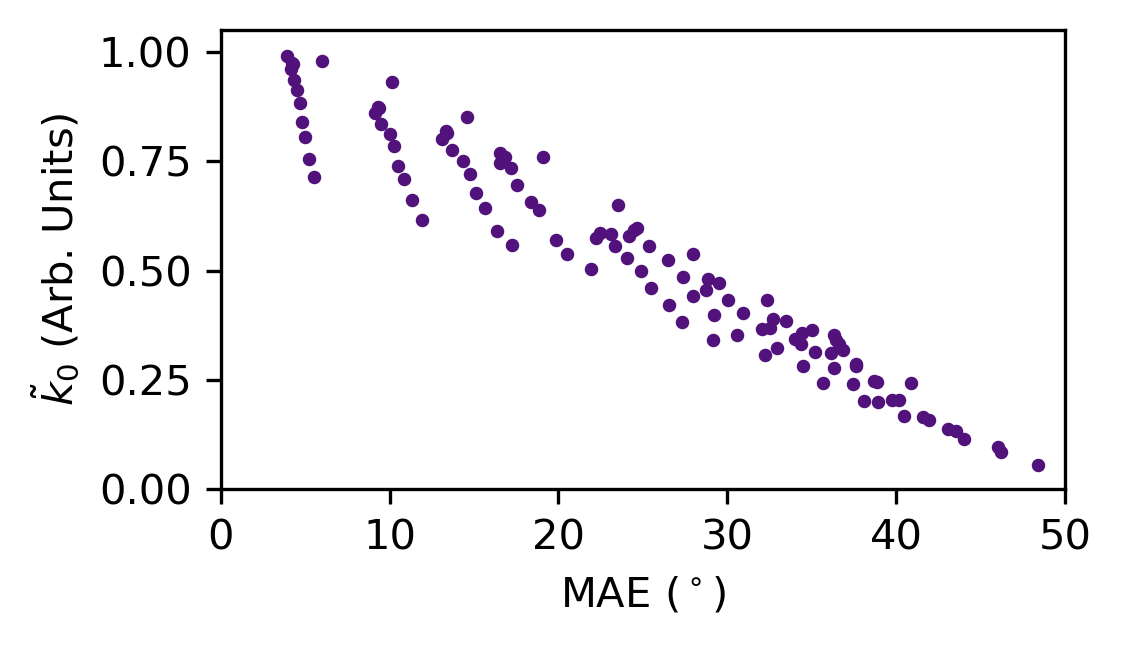}
    \caption{Plot of $MAE$ against $\tilde{k}_0$ for all the results from Figure~\ref{fig:HybridPitchEquivalent}. There is a decreasing trend but it is not strictly monotonic; unfortunately the relationship between phase error and trap stiffness is not straightforward.}
\end{figure}

\section{Spheroid Trajectories}\label{SI:RawTrajectories}

\begin{figure}[H]
    \centering
    \includegraphics[width=\linewidth]{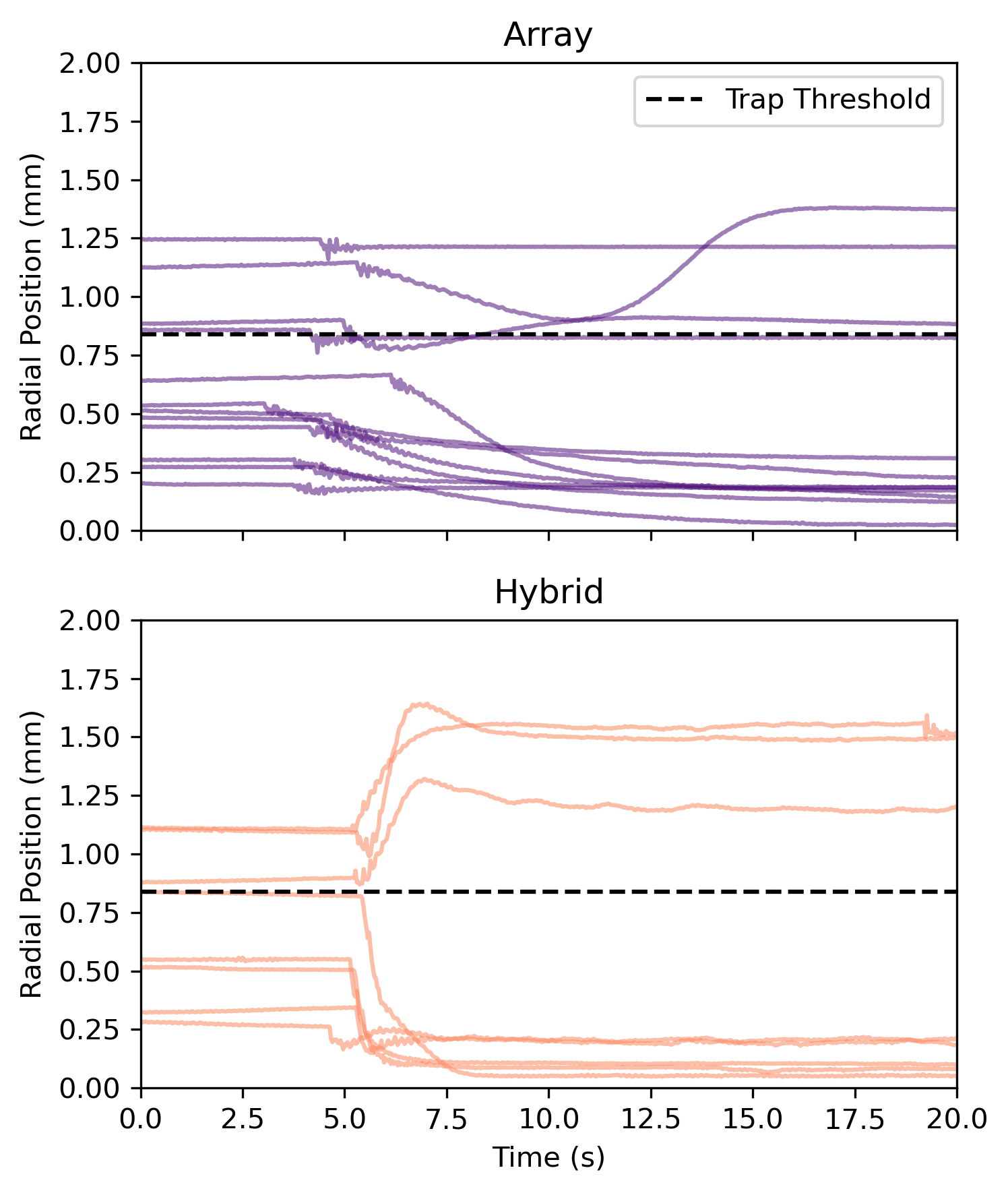}
    \caption{Raw radial trajectories of the spheroid when the vortex trap is turned on.  The trap is only turned on after $\sim$\qty{5}{s} to show the movement, or lack thereof, of the samples when the trap is off.}
    \label{SI:RadTraj}
\end{figure}

\begin{figure}[H]
    \centering
    \includegraphics[width=\linewidth]{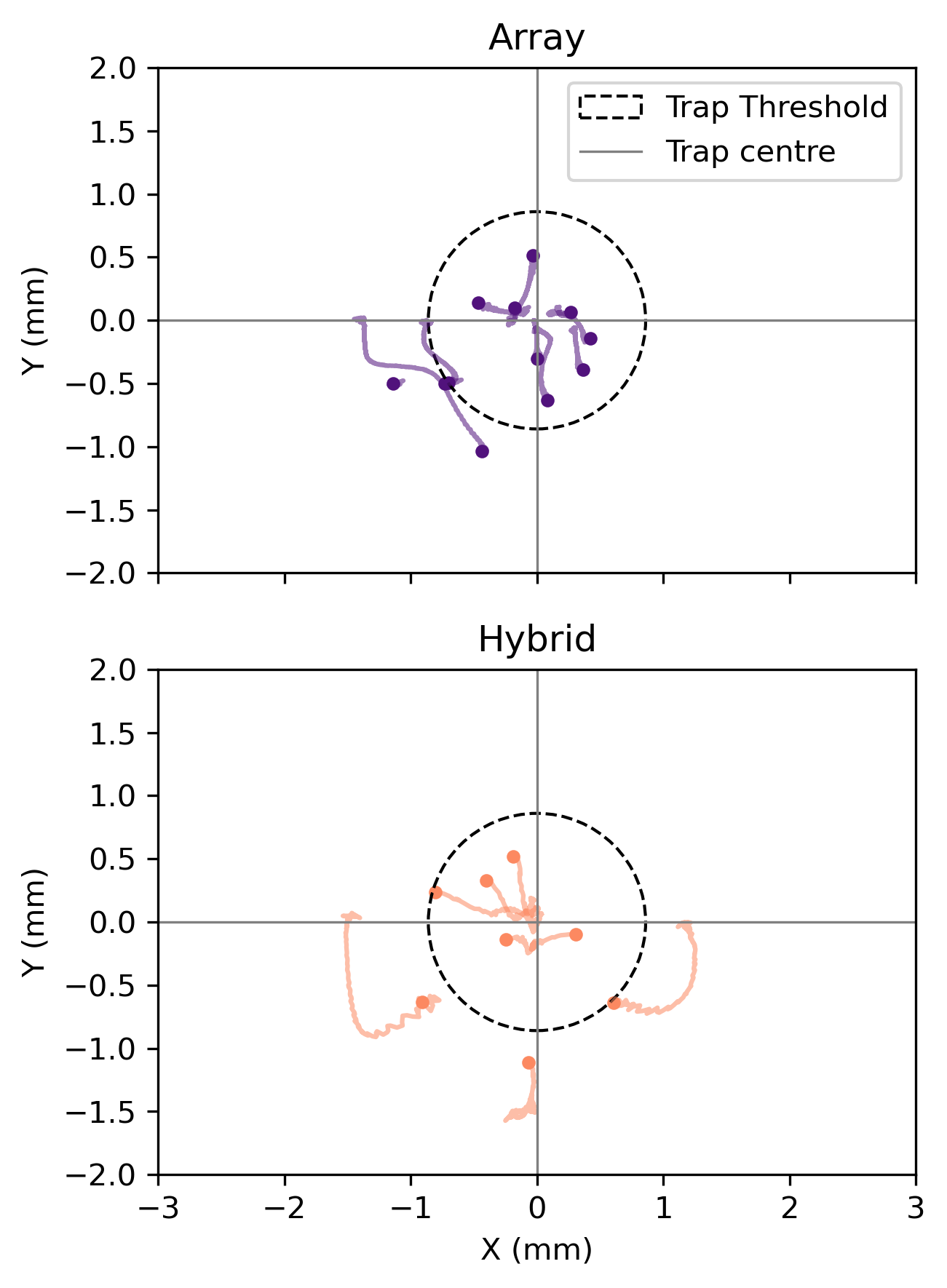}
    \caption{Trajectories of the spheroid for each repeat with (Hybrid) and without (Array) the lens. The trap threshold indicates the radius outside of which the spheroid will not be trapped. Only the trapped spheroids are included in Figure~\ref{fig:RadTraj}.}
    \label{SI:2DTraj}
\end{figure}

\section{Surface Deformation}\label{app:SurfDef}

\begin{figure}[H]
    \begin{subfigure}{\linewidth}
        \centering
        \includegraphics[width=\linewidth]{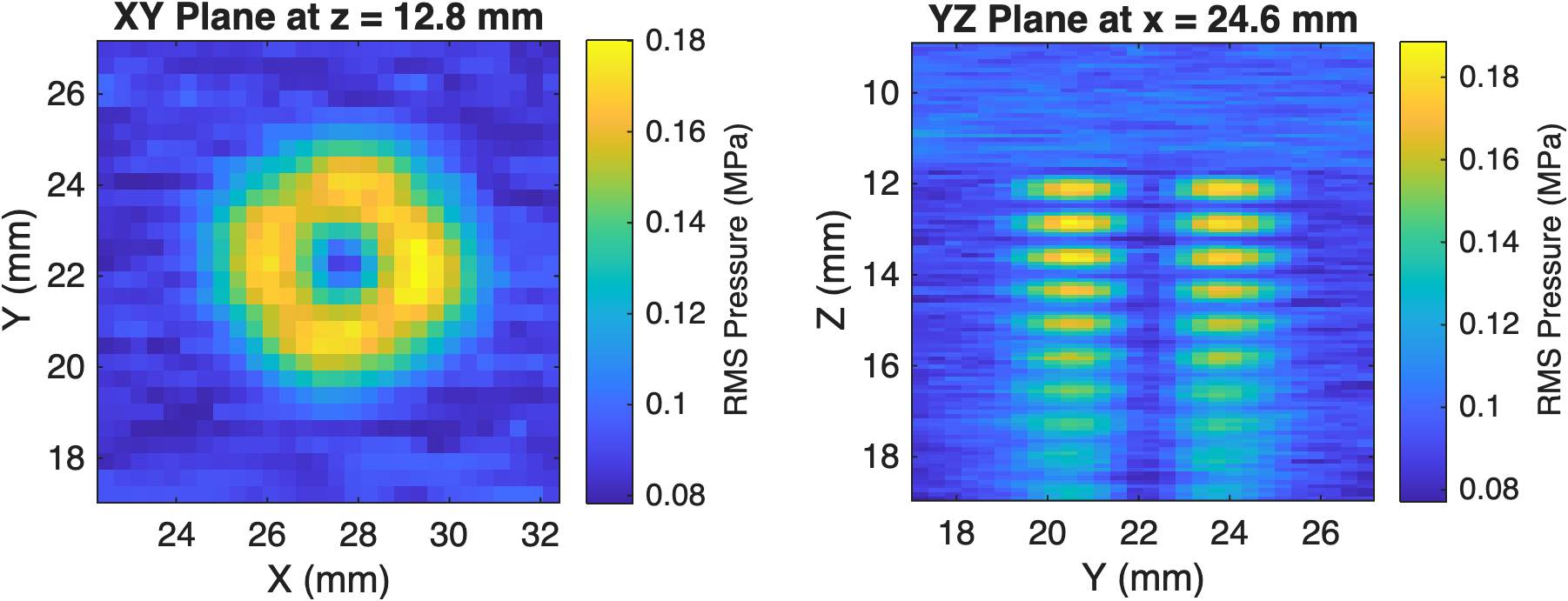}
        \caption{$5V_{pk-pk}$}
        \label{SI:FOh2p5V}
    \end{subfigure}
    \vfill
    \begin{subfigure}{\linewidth}
        \centering
        \includegraphics[width=\linewidth]{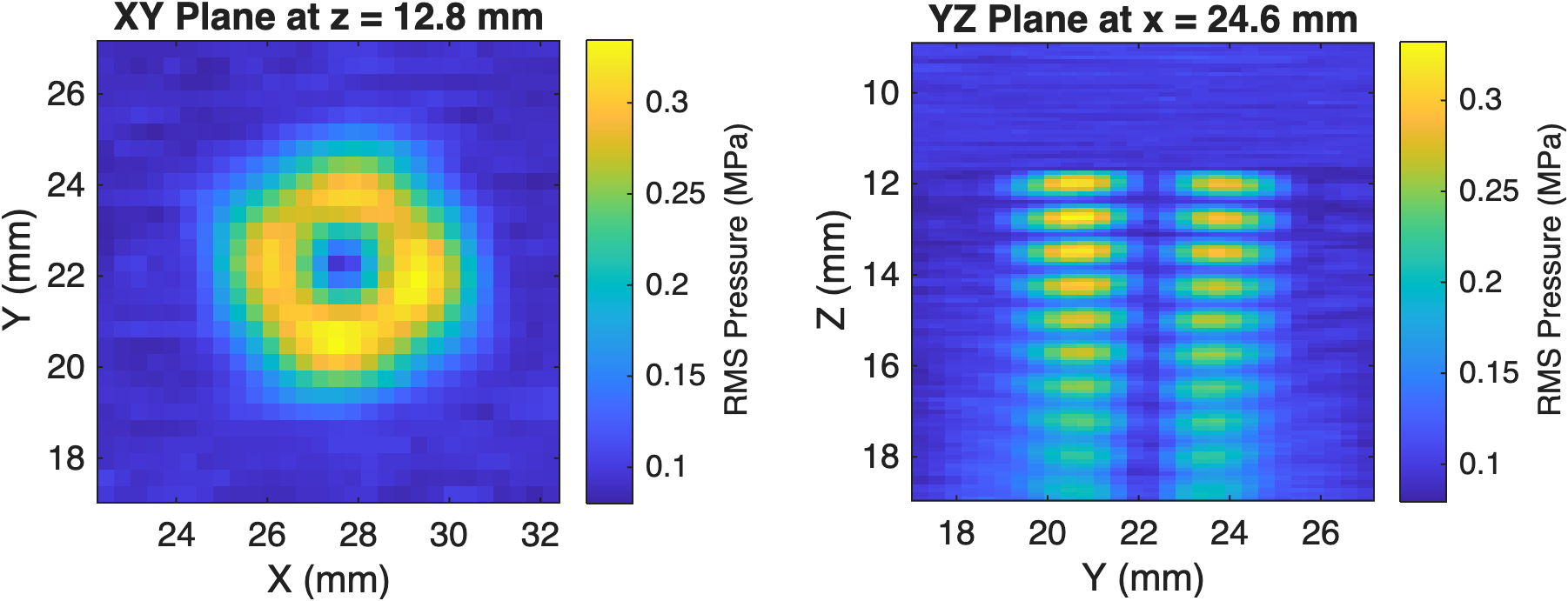}
        \caption{$10V_{pk-pk}$}
        \label{SI:FOH5V}
    \end{subfigure}
    \vfill
    \begin{subfigure}{\linewidth}
        \centering
        \includegraphics[width=\linewidth]{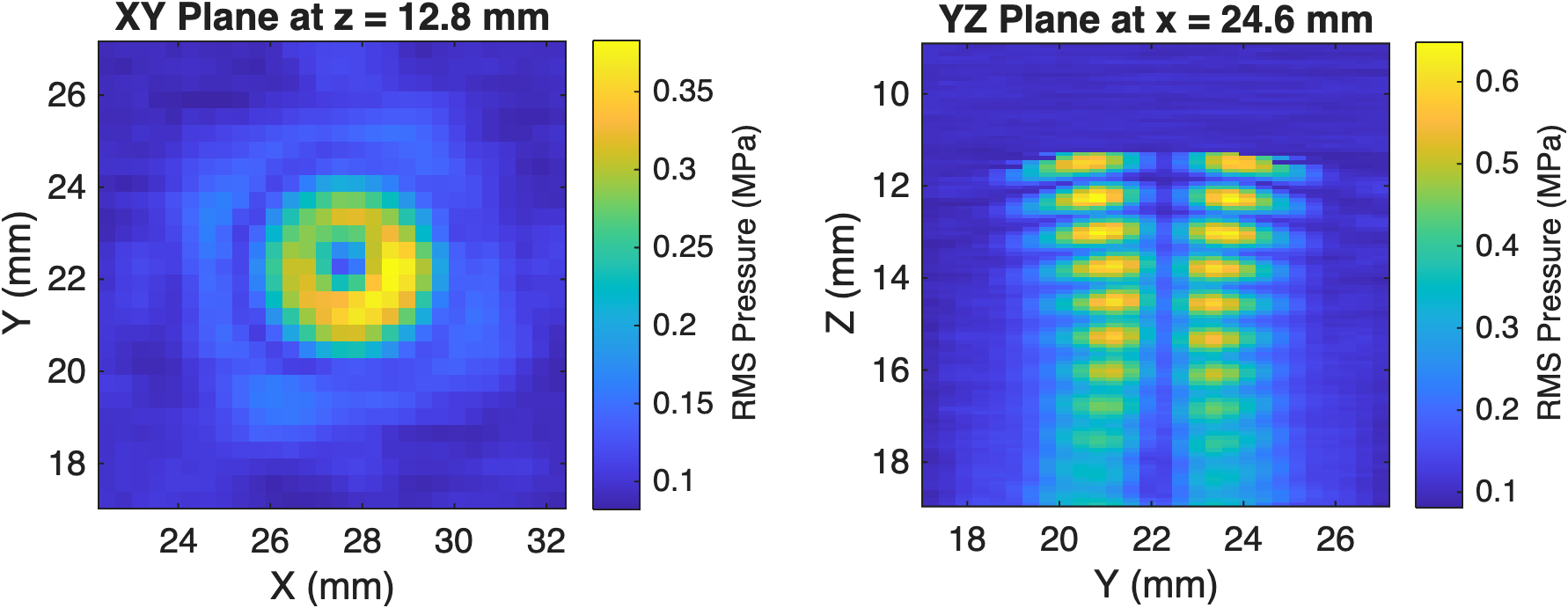}
        \caption{$15V_{pk-pk}$}
        \label{SI:FOH7p5}
    \end{subfigure}
    \vfill
    \begin{subfigure}{\linewidth}
        \centering
        \includegraphics[width=\linewidth]{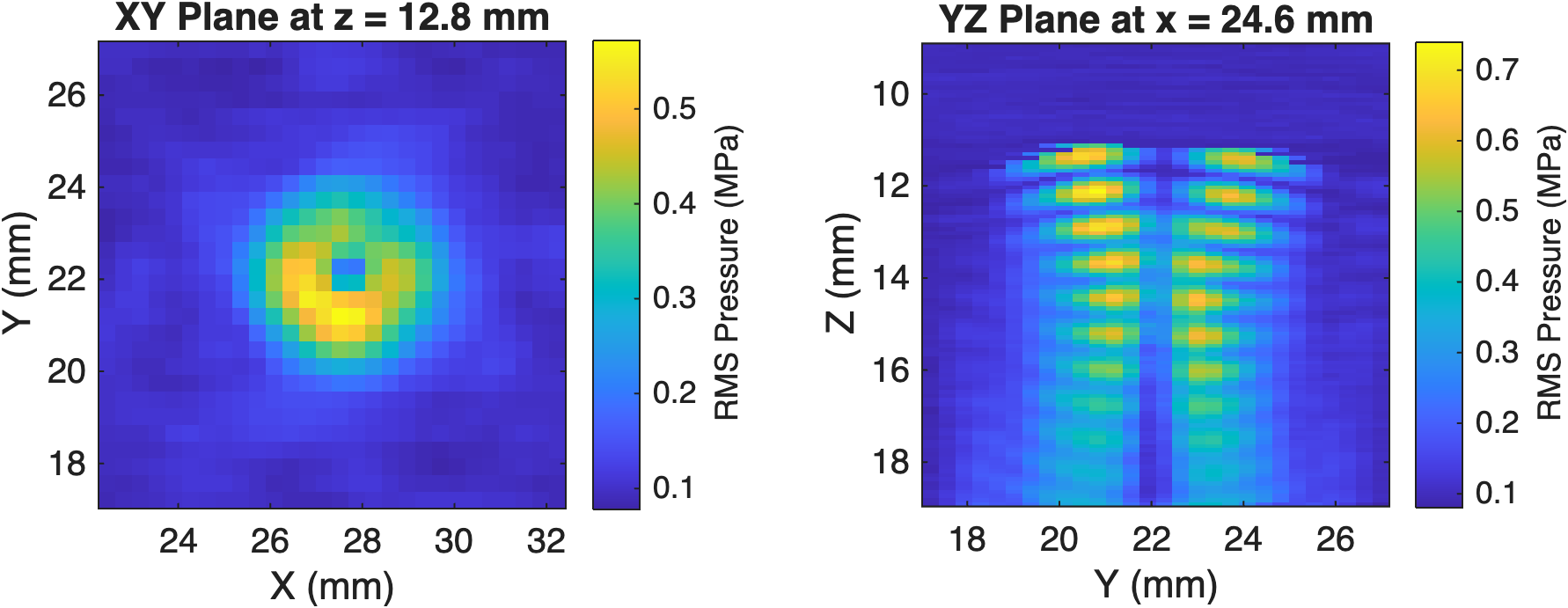}
        \caption{$20V_{pk-pk}$}
        \label{SI:FOH10V}
    \end{subfigure}
    \caption{Hydrophone scans showing the distortion of the acoustic field induced by the curvature of the surface of the water.}
    \label{SI:SurfaceDistortion}
\end{figure}

\newpage

\section{Photos of Hardware}\label{app:Photos}
\begin{figure}[H]
    \centering
    \includegraphics[width=\linewidth]{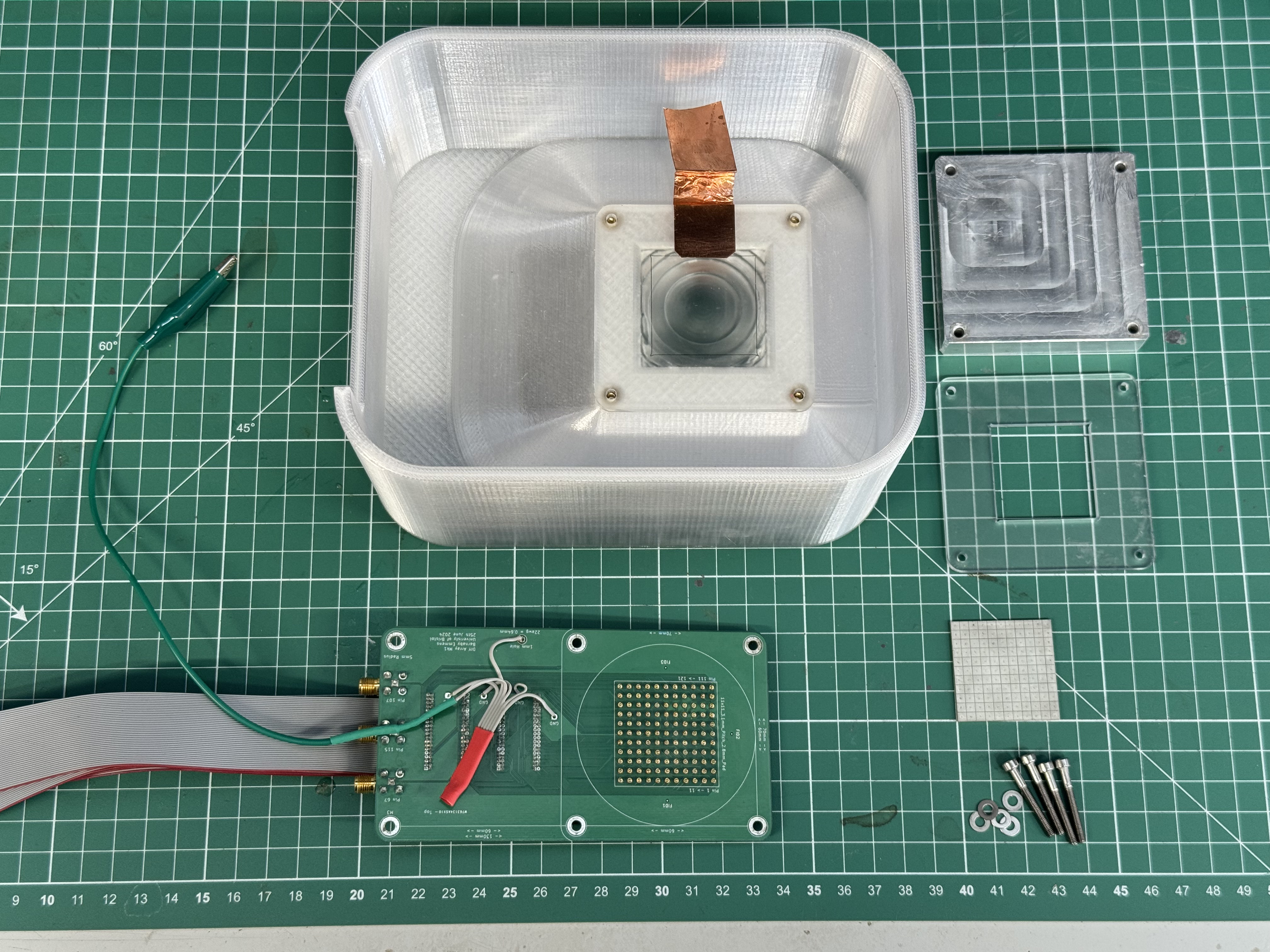}
    \caption{A disassembled HyHAT.}
    \label{SI:Mk2Photo}
\end{figure}

\begin{figure}[H]
    \centering
    \includegraphics[width=0.8\linewidth]{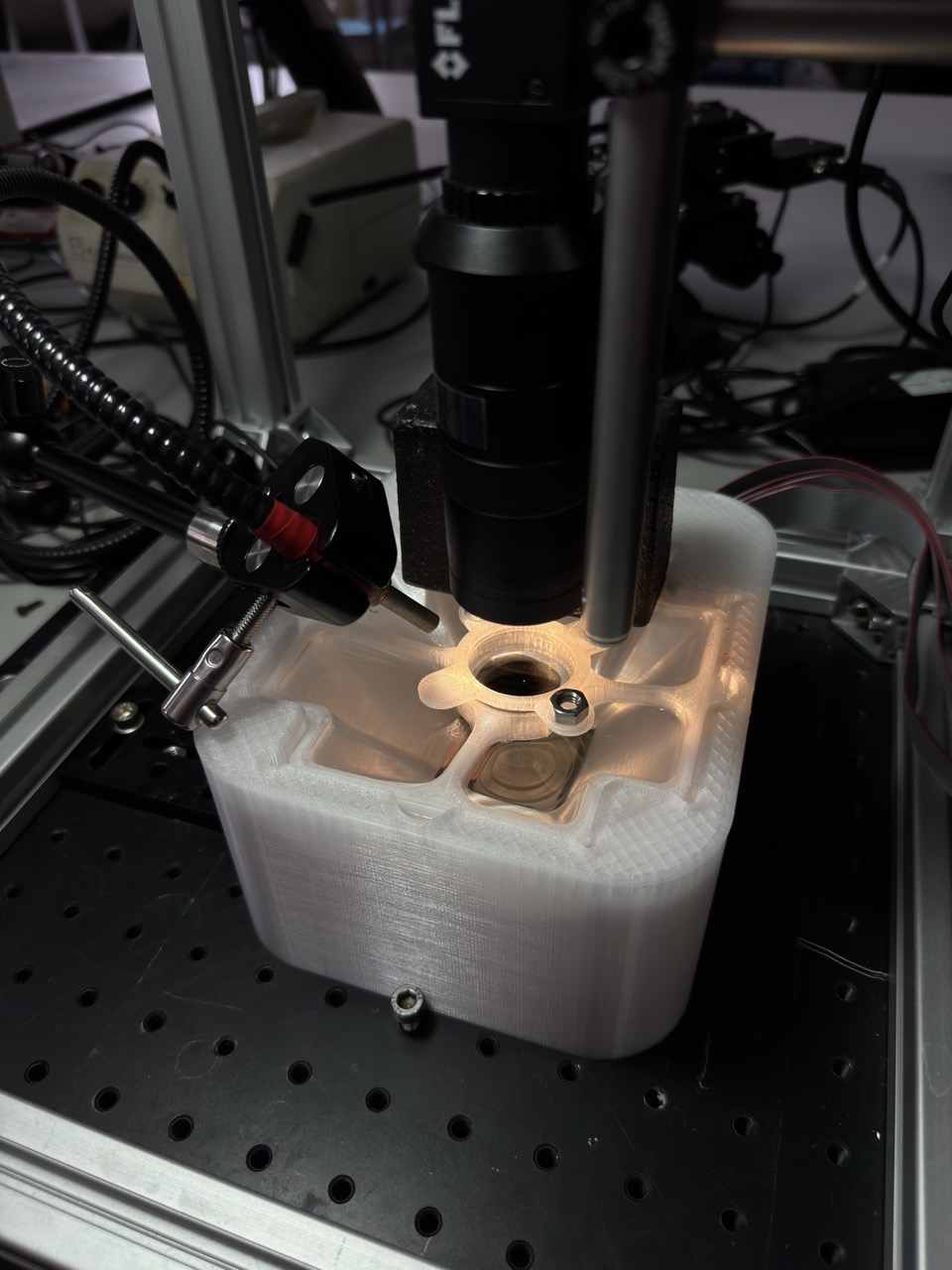}
    \caption{Photo of the assembled HyHAT performing spheroid manipulation.}
    \label{SI:Mk2PhotoInAction}
\end{figure}

\bibliography{zotrefs}

\end{document}